\documentclass[aps,prl,amsmath,twocolumn,superscriptaddress,letterpaper,floatfix]{revtex4-1}
\usepackage{graphicx,color}
\usepackage{verbatim}
\usepackage{amssymb}   
\usepackage{amsmath}
\usepackage{amsfonts}
\usepackage{mathdots}
\usepackage{hyperref}
\usepackage{epsfig}

\usepackage{braket}
\usepackage{bm}
\usepackage{makecell}
\usepackage{soul}
\usepackage{esint}
\usepackage{footnote}
\usepackage{booktabs}

\begin{document}

\title{Altermagnetic Superlattice: Imaging Real-Space Spin Signatures} 
  \author{Xing-Yao Guo}
   \affiliation{Department of Physics, The Hong Kong University of Science and Technology,
Clear Water Bay, Kowloon, Hong Kong}
   
  \author{Xizhi Fu}
 \affiliation{Department of Physics, The Hong Kong University of Science and Technology,
Clear Water Bay, Kowloon, Hong Kong}

\author{Jin-Xin Hu}
\email{jxhu@tias.ac.cn}
\affiliation{Tsientang Institute for Advanced Study, Zhejiang 310024, China}
\affiliation{Department of Physics, The Hong Kong University of Science and Technology, Clear Water Bay, Kowloon, Hong Kong}	

\author{K. T. Law}
\affiliation{Department of Physics, The Hong Kong University of Science and Technology,
Clear Water Bay, Kowloon, Hong Kong}

  \date{\today}
  \begin{abstract}
Altermagnetism is characterized by distinctive momentum-dependent spin splitting, yet identifying its real-space signatures in two-dimensional materials remains challenging. 
In this Letter, we show that the momentum-dependent spin splitting can be converted into a mesoscopic real-space fingerprint by subjecting the altermagnet to an electrostatic superlattice potential.
For a $d$-wave altermagnet, the spin-polarized local density of states exhibits a characteristic $d$-wave spatial pattern within each supercell.
This mesoscopic pattern offers a new route to identifying altermagnetic order by spin-polarized scanning tunneling microscopy without resolving the atomic-scale magnetic sublattices. 
Beyond this equilibrium spin signature, local spin photocurrents can be induced in the altermagnetic superlattice by spatially uniform illumination. 
Depending on the light polarization, these spin photocurrents form distinct spatial textures, including novel nanoscale vortices.
Our results therefore establish artificial superlattices as a platform for real-space identification of altermagnetic order and optical control of spin-current textures.
\end{abstract}
\maketitle

\begin{figure}[!t]
	\centering \includegraphics[width=\columnwidth]{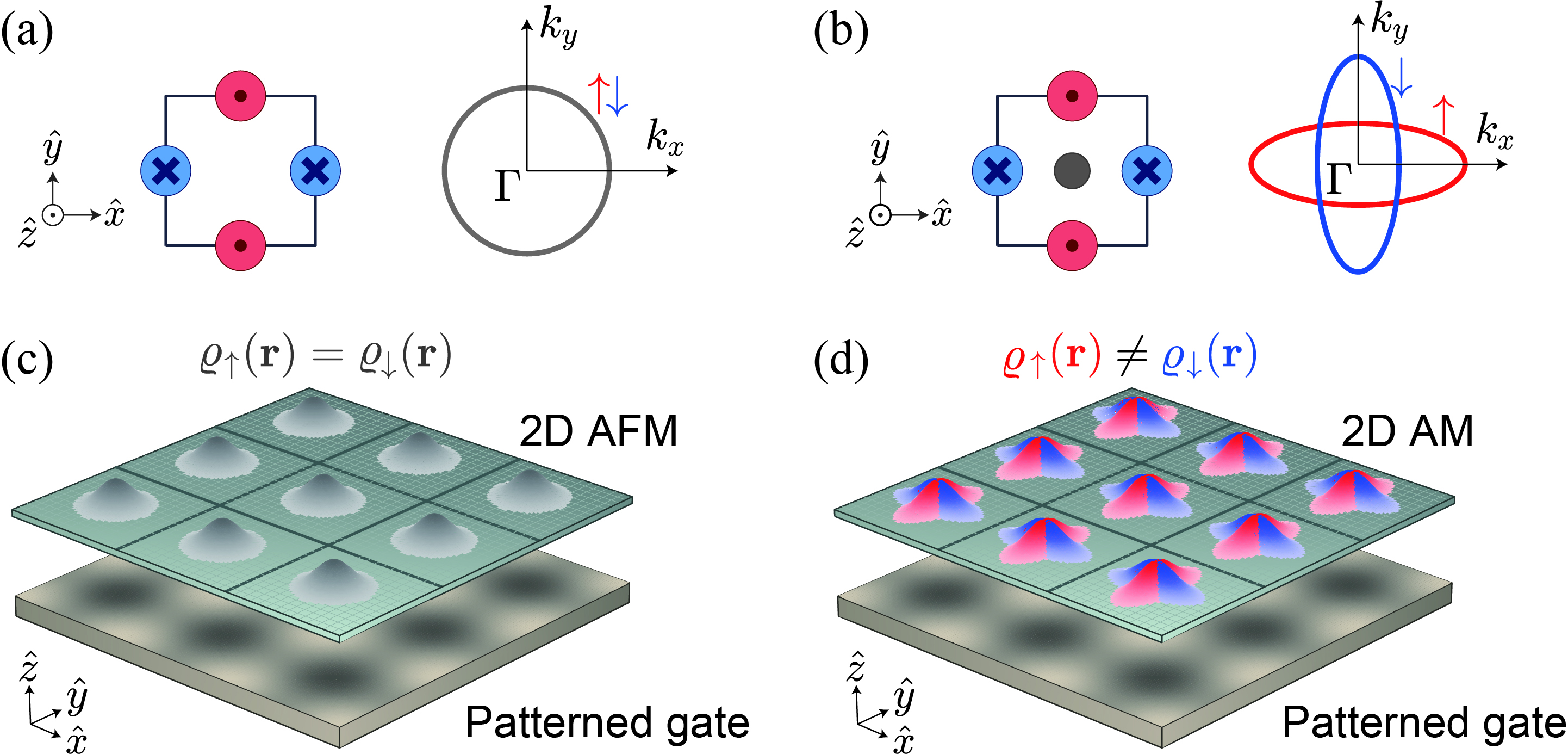}
    \caption{(a) Magnetic order and spin-degenerate Fermi contours of a conventional antiferromagnet (AFM).
    Red and blue sites carry magnetic moments along $+\hat z$ and $-\hat z$, respectively.
    The two magnetic sublattices are related by a translation.
    (b) Magnetic order and spin-split Fermi contours of an altermagnet (AM).
    The two magnetic sublattices are related by $C_{4z}$.
    The central gray site is nonmagnetic.
    Spin-orbit coupling is neglected in (a) and (b).
    (c),(d) Schematic spin-resolved local densities of states, $\varrho_\uparrow(\bm r)$ and $\varrho_\downarrow(\bm r)$, for the two-dimensional AFM and AM subject to a patterned gate, respectively.
    In both systems, the local density of states exhibits periodic spatial modulation on the superlattice length scale.
    The two spin components coincide in the AFM, $\varrho_\uparrow(\bm r)=\varrho_\downarrow(\bm r)$, whereas in the AM they exhibit distinct, anisotropic spatial distributions, $\varrho_\uparrow(\bm r)\neq\varrho_\downarrow(\bm r)$.
	}  
	\label{fig1}
\end{figure}

\emph{Introduction.}---Altermagnets are an unconventional class of magnetic systems in which sublattices carrying opposite magnetic moments are related by crystal symmetries other than inversion or translation~\cite{vsmejkal2022emerging,bai2024altermagnetism,song2025altermagnets}.
Although these symmetries enforce spin compensation in altermagnets, their electronic bands typically exhibit nonrelativistic spin splitting~\cite{wu2004,vsmejkal2020crystal,samanta2020,yuan2020giant,ma2021multifunctional,mazin2021} [Fig.~\ref{fig1}(b)], in contrast to the spin-degenerate bands of conventional antiferromagnets without spin-orbit coupling [Fig.~\ref{fig1}(a)].
This unconventional spin-split band structure enables altermagnets to generate distinctive noncollinear spin currents~\cite{makoto2019,hayami2019momentum,rafael2021,dingfu2021}.
Additionally, altermagnets offer potential advantages for spintronic applications~\cite{lei2024,zhou2025,duan2025antiferroelectric,gu2025ferroelectric,vakili2025spin,xizhi2026,jungwirth2026altermagnetic}, motivating an intense search for materials and heterostructures exhibiting altermagnetic order~\cite{osumi2024observation,reimers2024direct,ding2024large,hu2025catalog}.

Widespread efforts to identify altermagnets have focused on signatures in topological transport~\cite{chen2025probing}, unconventional superconducting states~\cite{ouassou2023dc,zhu2023topological,ghorashi2024altermagnetic,zhang2024finite,banerjee2024altermagnetic,hu2025nonlinear,chakraborty2025perfect}, and nonlinear responses~\cite{fang2024quantum,yang2026nonlinear,yoshida2026quantization}.
Beyond these symmetry-allowed response signatures, spin- and angle-resolved photoemission spectroscopy (SARPES) directly resolves the spin-split electronic bands and has therefore become an essential tool for identifying altermagnets~\cite{krempasky2024altermagnetic,liu2024absence,zhang2025crystal,jiang2025metallic}.
Complementing this momentum-space characterization, neutron diffraction~\cite{regmi2025altermagnetism,sun2025antiferromagnetic,liu2026observation} and spin-polarized scanning tunneling microscopy (STM)~\cite{wang2025atomic,gu2026realspace,candelora2026discovery,kessler2026moire} probe the underlying magnetic structure, resolving bulk magnetic order and local surface spin textures, respectively.
Despite these diverse experimental approaches, challenges remain in characterizing monolayer altermagnets: SARPES requires a sufficiently large, uniform, and clean sample area to obtain adequate spin-resolved photoemission signals; neutron diffraction yields a weak magnetic scattering signal from an atomically thin sample; and the local spin texture measured by spin-polarized STM does not by itself uniquely distinguish altermagnetism from conventional antiferromagnetism.
These limitations motivate the development of new approaches to identifying altermagnetism in monolayer materials.

\begin{figure}[!t]
		\centering
		\includegraphics[width=1\columnwidth]{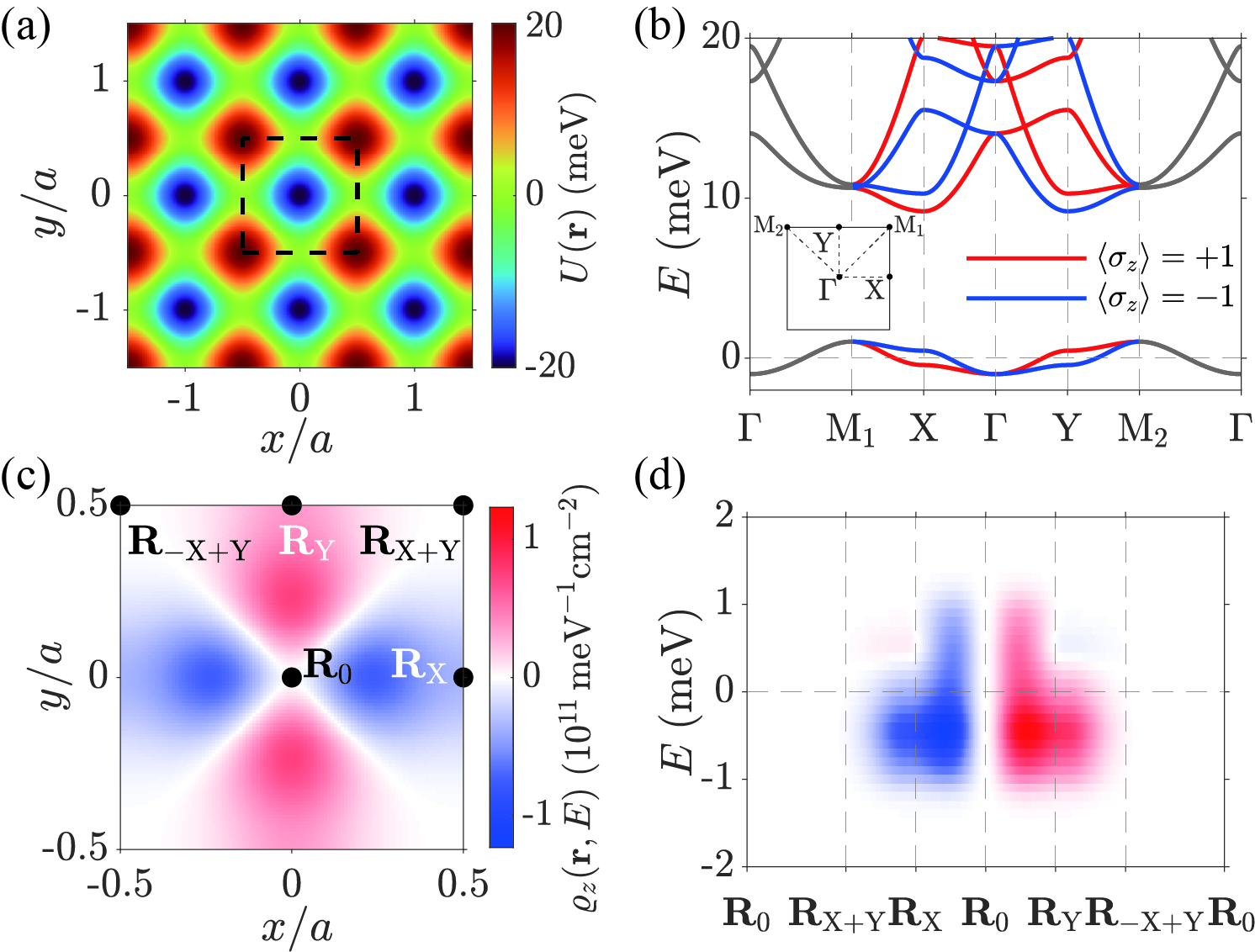}
		\caption{ 
            (a) Superlattice potential $U(\bm r)$ defined in Eq.~\eqref{eq_U}.
            The dashed square outlines a supercell centered at $\bm r=\bm 0$.
            (b) Minibands of the altermagnetic superlattice described by Eq.~\eqref{eq_H0} along the indicated high-symmetry path.
            Red, blue, and gray represent spin polarizations of $+1$, $-1$, and $0$, respectively.
            The inset shows the mini-Brillouin zone and the corresponding high-symmetry path.
            (c) Spatial distribution of the spin-polarized local density of states, $\varrho_z(\bm r,E)$, at $E=0$.
            Black dots indicate the high-symmetry points in real space.
            (d) Energy dependence of $\varrho_z(\bm r,E)$ along the real-space path connecting the points marked in (c).
			The parameters are $m=0.3m_e$, $\epsilon_0=-4.7~\mathrm{meV}$,
			$\delta_z=-25~\mathrm{meV\,nm^2}$, $U_0=-5~\mathrm{meV}$,
			$a=18~\mathrm{nm}$, and $k_{\mathrm B}T=0.1~\mathrm{meV}$, where $m_e$ is the free-electron mass. 
		}
		\label{fig2}
	\end{figure}

\begin{figure}[!t]
		\centering
		\includegraphics[width=1\columnwidth]{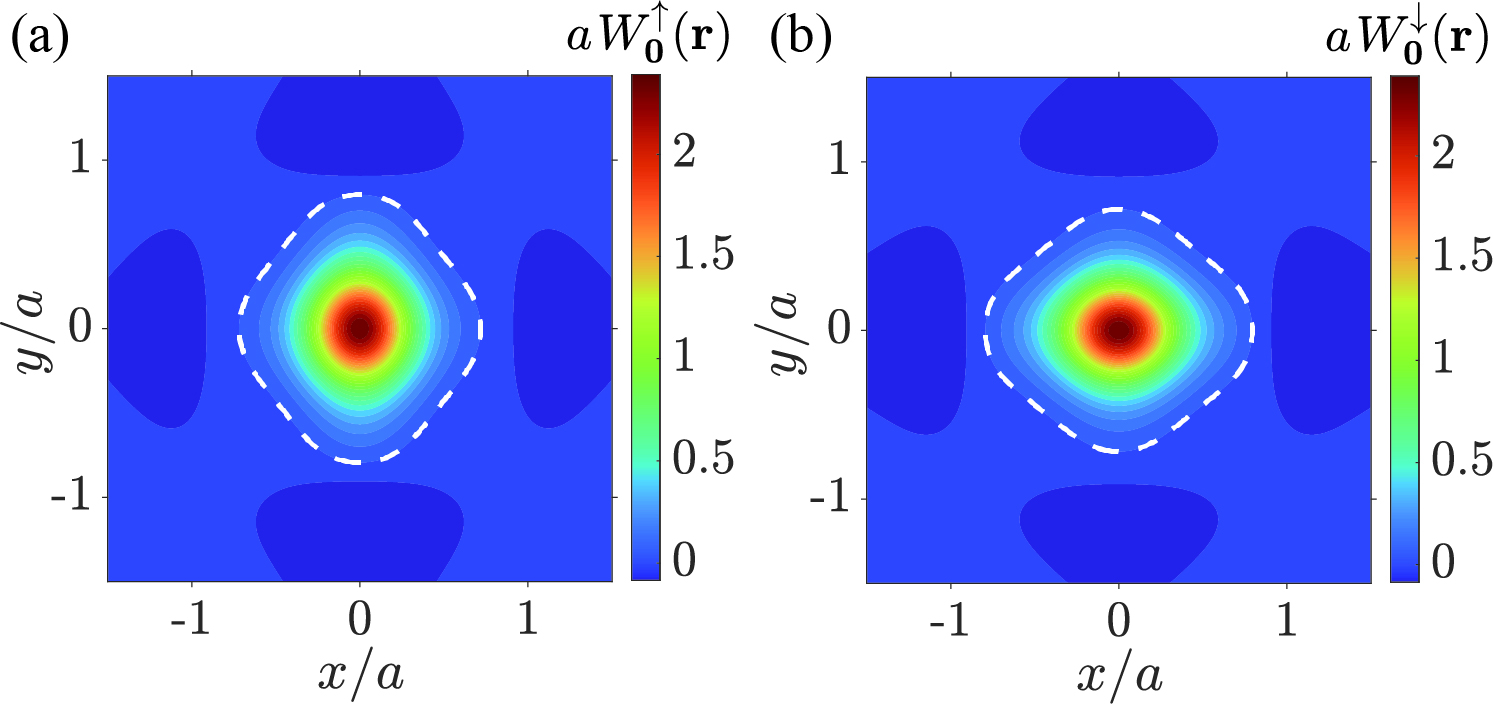}
        \caption{(a),(b) Wannier functions centered at $\bm R=\bm 0$ for the spin-up and spin-down branches of the two lowest minibands in Fig.~\ref{fig2}(b), respectively.
        The dashed white ellipses highlight the anisotropic spatial profiles of the Wannier orbitals.
        A symmetry-preserving gauge choice ensures $W_{\bm 0}^{\downarrow}(\bm r)=W_{\bm 0}^{\uparrow}(C_{4z} \bm r) =W_{\bm 0}^{\uparrow}(C_{2,[110]} \bm r)$.
		Parameters are the same as those in Fig.~\ref{fig2}. }
		\label{fig3}
	\end{figure}

\begin{figure*}[htbp]
	\centering
	\includegraphics[width=1\linewidth]{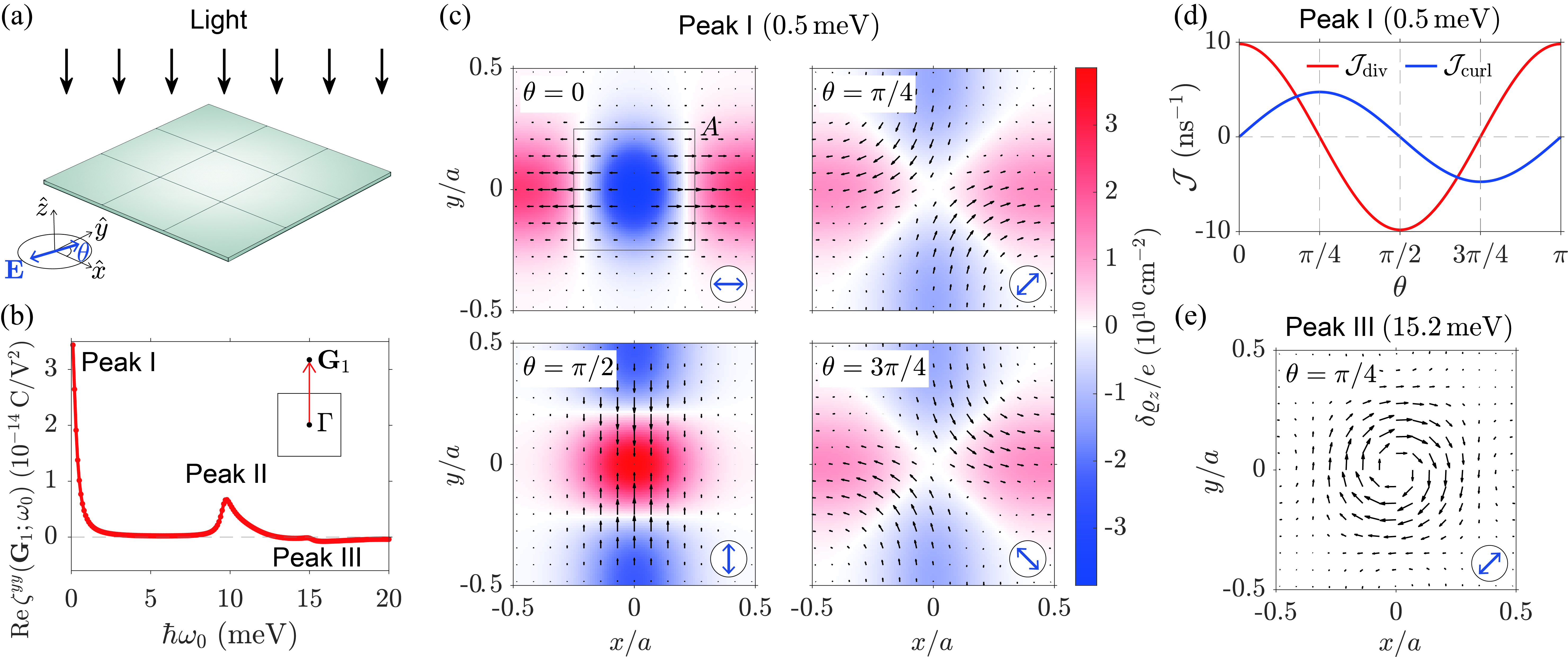}
	\caption{
            (a) Schematic illustration of the altermagnetic superlattice illuminated by spatially uniform, normally incident light.
            The light is linearly polarized, with the polarization angle $\theta$ measured from the $x$ axis.
            (b) Photon-energy dependence of the real part of the spin-density response coefficient $\zeta^{yy}(\bm G_1;\omega_0)$, with three prominent peaks labeled I, II, and III.
            The inset shows $\bm G_1=(2\pi/a)(0,1)$ relative to $\Gamma$ in the mini-Brillouin zone.
            (c) Induced spin density $\delta\varrho_z/e$ (color map) and spin photocurrent $\bm j_z/e$ (arrows) within one supercell at $\hbar\omega_0=0.5~\mathrm{meV}$, near peak I, for polarization angles $\theta=0,\pi/4,\pi/2$, and $3\pi/4$.
            The blue double-headed arrows in the circles indicate the light polarization.
            (d) Polarization-angle dependence of the integrated divergence, $\mathcal J_{\rm div}=\int_A d^2r\, \bm\nabla\cdot(\bm j_z/e)$, and integrated curl, $\mathcal J_{\rm curl}=\int_A d^2r\, [\bm\nabla\times(\bm j_z/e)]_z$, at the photon energy used in (c).
            These quantities characterize the net outflow and circulation around the potential minimum, respectively.
            $A=[-a/4,a/4]^2$ is the symmetric integration region enclosed by the gray boundaries in (c).
            (e) Spin-photocurrent texture at $\hbar\omega_0=15.2~\mathrm{meV}$, near peak III, for $\theta=\pi/4$, exhibiting a vortex centered at the origin.
            Other model parameters are as in Fig.~\ref{fig2}, with an energy broadening of $\hbar\eta=0.3~\mathrm{meV}$.
            The illumination intensity in (c)--(e) is $I=5\times10^6~\mathrm{W\,m^{-2}}$.
        }  
	\label{fig4}
\end{figure*}

In this Letter, we show that superlattice engineering produces a mesoscopic spin-polarization pattern that provides a direct real-space signature of altermagnetism. 
We consider a 2D $d$-wave altermagnet subject to an electrostatic superlattice potential generated by a patterned dielectric layer or a periodic gate array [Figs.~\ref{fig1}(d) and~\ref{fig2}(a)].
Such artificial superlattices have been experimentally realized~\cite{forsythe2018band,li2021anisotropic,barcons2022engineering,wang2024dispersion,tan2024designing} and offer greater flexibility in controlling the symmetry and strength of the modulation than twisted-layer moir\'e superlattices~\cite{cao2018unconventional,cao2018correlated,wu2019topological,cai2023signatures,park2023observation,zeng2023thermodynamic,xu2023observation}. 
The periodic potential reconstructs the electronic bands into minibands within the mini-Brillouin zone [Fig.~\ref{fig2}(b)]. 
The two lowest minibands retain the characteristic $d$-wave spin splitting of the parent altermagnet. 
When the Fermi energy lies within these minibands, the spin-polarized local density of states (LDOS) exhibits a characteristic $d$-wave spatial pattern within each supercell [Figs.~\ref{fig2}(c) and~\ref{fig2}(d)].
This unconventional pattern can be explained by the anisotropic Wannier orbitals of opposite spin that are related by a fourfold rotation [Fig.~\ref{fig3}].
Moreover, the spin density is redistributed under uniform illumination, accompanied by nonvanishing local spin photocurrents within each supercell [Fig.~\ref{fig4}(c)].
The spin-photocurrent textures can be manipulated by the light polarization and exhibit nanoscale vortices in the interband regime [Fig.~\ref{fig4}(e)]. 

{\emph{Altermagnetic superlattice.}}---To capture the essential physics, we consider a 2D $d$-wave altermagnet subject to a superlattice potential, described by the Hamiltonian
\begin{equation}
	H_0 = H_{\mathrm{AM}}(-i\bm{\nabla}_{\bm r})
	+ U(\bm r).
	\label{eq_H0}
\end{equation} 
The first term describes the low-energy physics of the $d$-wave altermagnet:
\begin{equation}
	H_{\mathrm{AM}}(\bm k)
	= \left(\frac{\hbar^2k^2}{2m}-\epsilon_0\right)\sigma_0
	+ \delta_z(k_x^2-k_y^2)\sigma_z.
	  \label{eq_HAM}
\end{equation} 
Here, $m$ is the effective mass, $\epsilon_0$ is an energy offset, and $\delta_z$ sets the strength of the altermagnetic spin splitting.
The nontrivial spin point group of $H_{\mathrm{AM}}$ is generated by $[E\Vert I]$, $[E\Vert C_{2x}]$, and $[C_2\Vert C_{4z}]$, where the operations to the left and right of $\Vert$ act in spin space and real space, respectively.
Here, $E$ and $C_2$ denote the identity and a twofold spin rotation about an axis perpendicular to $z$, respectively. $I$ denotes spatial inversion.  
A patterned dielectric layer can induce a periodic electrostatic superlattice potential in the two-dimensional altermagnet.
We consider the following square superlattice potential with $C_{4z}$ rotational symmetry:
\begin{equation}
	U(\bm r)=2U_0[\cos(Gx)+\cos(Gy)],
	\label{eq_U}
\end{equation}
where $G=2\pi/a$ and $a$ is the superlattice constant.
We set $U_0=-5~\mathrm{meV}$ so that the potential has a minimum at $\bm r=\bm 0$.
Figure~\ref{fig2}(a) shows the superlattice potential in Eq.~\eqref{eq_U}, with the dashed square outlining the unit cell centered at $\bm r=\bm 0$. The potential couples equally to both spin components and preserves the spin-group symmetries of the $d$-wave altermagnet. 
	
We obtain the minibands by diagonalizing $H_0$ in a plane-wave basis.
Figure~\ref{fig2}(b) shows the resulting band structure along the high-symmetry path in the mini-Brillouin zone indicated in the inset.
The two lowest minibands lie near the Fermi level, have narrow bandwidths of approximately $2~\mathrm{meV}$, and are separated from higher-energy bands by a gap of approximately $10~\mathrm{meV}$.
The characteristic $d$-wave altermagnetic spin splitting is preserved: the spin branches are degenerate along the diagonals $\Gamma\text{-}\rm M$, while the dispersions along $\Gamma\text{-}\rm X$ and $\Gamma\text{-}\rm Y$ are related by a $C_{4z}$ rotation combined with spin reversal.
	
The spin-polarized LDOS is
\begin{equation}
	\varrho_z(\bm r,E) =
	\frac{1}{N}\sum_{n,\bm k}
	\psi_{n\bm k}^\dagger(\bm r)\sigma_z\psi_{n\bm k}(\bm r) [-f'(E_{n\bm k}-E)].
	\label{eq_LDOS}
\end{equation}
Here, $\psi_{n\bm k}(\bm r)$ are the Bloch eigenstates of $H_0$ with energies $E_{n\bm k}$, and $N$ is the number of sampled momenta.
We use $f'(x)=\partial f(x)/\partial x$ for the derivative of the Fermi--Dirac distribution $f(x)=[e^{x/(k_{\mathrm B}T)}+1]^{-1}$ at temperature $T$.
Figure~\ref{fig2}(c) shows the spatial distribution of the spin-polarized LDOS at the Fermi energy ($E=0$) within the supercell outlined in Fig.~\ref{fig2}(a).

The spin-polarized LDOS respects the symmetries of the altermagnetic Hamiltonian and exhibits a pronounced $d$-wave pattern.
In particular, $\varrho_z$ changes sign between positions related by a fourfold rotation, $\varrho_z(\bm r,E)=-\varrho_z(C_{4z}\bm r,E)$, as enforced by the spin-group symmetry $[C_2\Vert C_{4z}]$.
The spin-group operations $[C_2\Vert C_{2,[110]}]$ and $[C_2\Vert C_{2,[1\bar10]}]$ combine twofold spatial rotations about the diagonals $x=\pm y$ with a spin flip, imposing $\varrho_z(\bm r,E)=-\varrho_z(C_{2,[110]}\bm r,E) =-\varrho_z(C_{2,[1\bar10]}\bm r,E)$.
Hence, $\varrho_z$ vanishes along both diagonals and changes sign across each diagonal. 
Figure~\ref{fig2}(d) further shows the energy dependence of $\varrho_z(\bm r,E)$ along a high-symmetry path in real space, with the points labeled in Fig.~\ref{fig2}(c).
Along the segments $\bm R_0$--$\bm R_{\rm X}$ and $\bm R_0$--$\bm R_{\rm Y}$, $\varrho_z$ takes opposite signs throughout the energy range of the two lowest minibands.
This spatially alternating spin polarization extends over the superlattice length scale and could be probed by spin-polarized STM.

To understand the emergent spatial anisotropy of the spin polarization, we construct exponentially localized Wannier functions for the two lowest minibands and express the spin-polarized LDOS in the Wannier basis.
Because the two spin branches do not hybridize, their Wannier functions can be constructed independently.
Figures~\ref{fig3}(a) and~\ref{fig3}(b) show the Wannier functions centered at $\bm R=\bm 0$ for the spin-up and spin-down branches, $aW^{\uparrow}_{\bm 0}(\bm r)$ and $aW^{\downarrow}_{\bm 0}(\bm r)$, respectively.
Both Wannier functions are centered at the superlattice potential minimum and extend anisotropically along the $x$ and $y$ directions.
This spatial anisotropy originates from the anisotropic kinetic energy in the two spin sectors.
For example, in the spin-up band, the kinetic-energy coefficient along $x$ is smaller than that along $y$, leading to stronger localization of $aW^{\uparrow}_{\bm 0}(\bm r)$ along $x$.
With a symmetry-preserving gauge choice, the spin-up and spin-down Wannier functions are related by the spin-group symmetries $[C_2\Vert C_{4z}]$ and $[C_2\Vert C_{2,[110]}]$ through $W_{\bm 0}^{\downarrow}(\bm r) =W_{\bm 0}^{\uparrow}(C_{4z}\bm r) =W_{\bm 0}^{\uparrow}(C_{2,[110]}\bm r)$.
At energies within the two lowest minibands and at sufficiently low temperatures, contributions from higher bands to the LDOS are negligible.
Near the potential minimum of the unit cell centered at $\bm R=\bm 0$, the LDOS of each spin branch is dominated by the Wannier function $W_{\bm 0}^{s}(\bm r)$.
The spin-polarized LDOS can therefore be approximated as
\begin{equation}
	\varrho_z(\bm r,E)
	\approx D(E)
	\left[
	\left|W_{\bm 0}^{\uparrow}(\bm r)\right|^2
	-
	\left|W_{\bm 0}^{\downarrow}(\bm r)\right|^2
	\right].
\end{equation}
Here, $D(E)=N^{-1}\sum_{\bm k}[-f'(E_{\bm k}^{\uparrow(\downarrow)}-E)]$ is the thermally broadened density of states, which is identical for the two spin branches by symmetry.
Near the potential minimum, the difference between the two Wannier-function densities accounts for the spin-polarized LDOS pattern shown in Fig.~\ref{fig2}(c).

\emph{Optical control of real-space spin textures.---}Having established the equilibrium real-space spin signature of the altermagnetic superlattice, we now investigate how illumination redistributes spin density and induces local spin currents. Inversion symmetry requires the spatially averaged second-order dc spin photocurrent to vanish but allows local spin currents to flow within each supercell. The induced spin density and spin photocurrents form spatial patterns within each supercell, constrained by the spin-group symmetries preserved under illumination and controlled by the light polarization.

We consider the altermagnetic superlattice under spatially uniform, normally incident monochromatic light of frequency $\omega_0$, as schematically illustrated in Fig.~\ref{fig4}(a). The electric field is $\bm E(t)=2\mathrm{Re}[\bm E(\omega_0)e^{-i\omega_0 t}]$, with $\bm E(-\omega_0)=\bm E^*(\omega_0)$.
The light is linearly polarized, with $\bm E(\omega_0)=E_0(\cos\theta\,\hat{\bm x} +\sin\theta\,\hat{\bm y})$, where $\theta$ denotes the polarization angle measured from the $x$ axis.
The second-order spin-density response with zero output frequency inherits the superlattice periodicity and takes the form
\begin{equation}
	\delta\varrho_z(\bm r)
	=
	\sum_{\bm G}
	\zeta^{\alpha\beta}(\bm G;\omega_0)
	E^\alpha(\omega_0)E^\beta(-\omega_0)
	e^{i\bm G\cdot\bm r},
	\label{eq_spin_density}
\end{equation}
where $\bm G$ is a superlattice reciprocal lattice vector and $\zeta^{\alpha\beta}$ is the spin-density response tensor. The response tensor $\zeta^{\alpha\beta}(\bm G;\omega_0)$ and the induced direct current (dc) spin photocurrent $\bm j_z(\bm r)$ are obtained by expanding the density matrix to second order in the optical electric field using the length-gauge coupling $e\bm E(t)\cdot\bm r$~\cite{Aversa1995,Ventura2017, Guo2026} (see Supplemental Material~\cite{SM}). Because $[H_0,\sigma_z]=0$, the spin density and spin current satisfy the continuity equation 
\begin{equation}
    \partial_t \delta\varrho_z(\bm r,t)
    + \bm\nabla\cdot\bm j_z(\bm r,t)
    = 0.
    \label{eq_continuity}
\end{equation}

We numerically calculate the spin-density redistribution and spin photocurrent for the altermagnetic superlattice described by Eq.~\eqref{eq_H0}.
Figure~\ref{fig4}(b) shows the real part of a representative spin-density response coefficient $\zeta^{yy}(\bm G_1;\omega_0)$ versus photon energy $\hbar\omega_0$, with $\bm G_1=G(0,1)$.
The spectrum exhibits three distinct peaks, labeled I, II, and III.  
The low-energy peak I is dominated by intraband processes, whereas peaks II and III originate from interband transitions between the two lowest nearly flat minibands and higher-energy bands.
Below, we examine the real-space responses at photon energies near peaks I and III.

Different light polarizations preserve different spin-group symmetries of the altermagnetic superlattice, resulting in distinct spin-density and spin-current patterns.
Each spin-group symmetry operation $[R_s\Vert R_r]$ preserved under illumination constrains the induced spin density and spin current according to
\begin{equation}
	\begin{aligned}
		\delta\varrho_z(\bm r)
	    &=\chi_{R_s}\,\delta\varrho_z(R_r^{-1}\bm r),\\
		\bm j_z(\bm r)
		&=\chi_{R_s}R_r\,\bm j_z(R_r^{-1}\bm r),
	\end{aligned}
\label{eq_response_sym}
\end{equation}
where $\chi_{R_s}=+1$ for $R_s=E$ and $\chi_{R_s}=-1$ for $R_s=C_2$. 
Figure~\ref{fig4}(c) shows the induced spin density (color map) and spin photocurrent (arrows) within one supercell for four representative polarization angles, $\theta=0,\pi/4,\pi/2$, and $3\pi/4$.
At $\hbar\omega_0=0.5~\mathrm{meV}$, near peak I, the response is dominated by intraband processes. 

For $\bm E\parallel\hat{\bm x}$, the preserved symmetries $[E\Vert C_{2x}]$ and $[E\Vert C_{2y}]$ require the induced spin density to be even in both $x$ and $y$, and the spin current on each coordinate axis must be parallel to that axis.
Moreover, because the Hamiltonian is separable in $x$ and $y$, the $y$-direction dynamics remain unperturbed by an $x$-polarized field, so the induced spin current has only an $x$ component.
The responses to $x$- and $y$-polarized light are related by the spin-group operation $[C_2\Vert C_{4z}]$.
Thus, rotating the light polarization from $x$ to $y$ rotates the spin-density and spin-current textures by $\pi/2$ and reverses their signs.
For $\bm E\parallel\hat{\bm x}+\hat{\bm y}$, the preserved symmetries $[C_2\Vert C_{2,[110]}]$ and $[C_2\Vert C_{2,[1\bar{1}0]}]$ require the induced spin density to change sign across both diagonals $x=\pm y$ and vanish along them.
The same symmetries also require the spin photocurrent on each diagonal to be perpendicular to that diagonal. 
Similarly, the spin-density and spin-current textures for light polarized along $\hat{\bm x}+\hat{\bm y}$ and $\hat{\bm x}-\hat{\bm y}$ are related by a $\pi/2$ rotation and an overall sign reversal under $[C_2\Vert C_{4z}]$. Table ~\ref{tab:optical_spin_symmetry} summarizes the spin-group constraints on the light-induced spin-density and spin-current distributions. Additionally, circularly polarized light preserves \([C_2\Vert C_{4z}]\), under which a fourfold spatial rotation reverses the spin density and transforms the spin current by the same rotation combined with a sign reversal.

To quantify the net outflow and circulation of the spin photocurrent around the potential minimum in Fig.~\ref{fig4}(c), we calculate the integrated divergence, $\mathcal J_{\rm{div}}=\int_A d^2r\,\bm\nabla\cdot(\bm j_z/e)$, and integrated curl, $\mathcal J_{\rm{curl}}=\int_A d^2r\, [\bm\nabla\times(\bm j_z/e)]_z$, as functions of the light polarization angle [Fig.~\ref{fig4}(d)].
Here, $A=[-a/4,a/4]^2$ is the symmetric integration region enclosed by the gray boundaries in Fig.~\ref{fig4}(c).  
For light polarized along $x$ or $y$, the symmetries discussed above require the out-of-plane spin-current curl to be odd in both $x$ and $y$, yielding $\mathcal J_{\rm{curl}}=0$ over the symmetric region $A$.
For light polarized along either diagonal, the spin-current divergence is odd under reflection across either diagonal, enforcing $\mathcal J_{\rm{div}}=0$, while a nonzero $\mathcal J_{\rm{curl}}$ is allowed by symmetry.
More generally, these symmetry constraints, together with the quadratic dependence on the electric field, imply $\mathcal J_{\rm{div}}\propto\cos(2\theta)$ and $\mathcal J_{\rm{curl}}\propto\sin(2\theta)$, as shown in Fig.~\ref{fig4}(d).
In particular, the symmetry-allowed circulation for
$\bm E\parallel\hat{\bm x}+\hat{\bm y}$ manifests as a spin-current vortex [Fig.~\ref{fig4}(e)] at a photon energy of $\hbar\omega_0=15.2~\mathrm{meV}$, near peak III, where interband transitions dominate the response.
Rotating the light polarization to $\bm E\parallel\hat{\bm x}-\hat{\bm y}$ reverses the circulation direction of the induced spin-current vortex.
Because the spin photocurrent has the periodicity of the superlattice, these vortices form a 2D spin-photocurrent vortex crystal~\cite{Hu2023, Agarwal2025}.
Under circularly polarized light, the preserved symmetry $[C_2\Vert C_{4z}]$ enforces $\mathcal J_{\rm div}=\mathcal J_{\rm curl}=0$, and the spin current exhibits a saddle-point pattern near the origin (see Supplemental Material~\cite{SM}).

\begin{table}
\caption{Spin-group constraints on the second-order spin-density response $\delta\varrho_z$ and spin photocurrent $\bm j_z$.
The pair $(p_a,p_b)_{ab}$ specifies even $(+)$ or odd $(-)$
parity under $a\to-a$ and $b\to-b$, respectively.
Here $u=(x+y)/\sqrt2$, $v=(x-y)/\sqrt2$, and
$(\bm j_z)_{u,v}=[(\bm j_z)_x\pm(\bm j_z)_y]/\sqrt2$.
For all polarizations, inversion requires
$\delta\varrho_z(-\bm r)=\delta\varrho_z(\bm r)$ and
$\bm j_z(-\bm r)=-\bm j_z(\bm r)$.
Symmetry does not determine the response amplitudes.}
\label{tab:optical_spin_symmetry}
\begingroup
\footnotesize
\setlength{\tabcolsep}{2pt}
\renewcommand{\arraystretch}{2.5}
\begin{ruledtabular}
\begin{tabular}{@{}llll@{}}
\noalign{\vskip -8pt}
Polarization & Operations & Density & Current \\
\hline
\makecell[l]{Linear\\$x$ or $y$}
& \makecell[l]{$[E\Vert C_{2x}]$\\
              $[E\Vert C_{2y}]$}
& $(+,+)_{xy}$
& \makecell[l]{$(\bm j_z)_x:(-,+)_{xy}$\\
              $(\bm j_z)_y:(+,-)_{xy}$} \\[3pt]
\makecell[l]{Linear\\$x+y$ or $x-y$}
& \makecell[l]{$[C_2\Vert C_{2,[110]}]$\\
              $[C_2\Vert C_{2,[1\bar{1}0]}]$}
& $(-,-)_{uv}$
& \makecell[l]{$(\bm j_z)_u:(+,-)_{uv}$\\
              $(\bm j_z)_v:(-,+)_{uv}$} \\[3pt]
\makecell[l]{Circular\\either helicity}
& $[C_2\Vert C_{4z}]$
& \makecell[l]{$\delta\varrho_z(C_{4z}\bm r)$\\
              $=-\delta\varrho_z(\bm r)$}
& \makecell[l]{$\bm j_z(C_{4z}\bm r)$\\
              $=-C_{4z}\bm j_z(\bm r)$} \\
\end{tabular}
\end{ruledtabular}
\endgroup
\end{table}

\emph{Discussion and Conclusion.}---Beyond these single-particle spin signatures, the narrow superlattice minibands provide a promising platform for exploring interaction-driven magnetic phases~\cite{shi2026}. At half filling of the two lowest minibands, corresponding to one electron per superlattice site, self-consistent Hartree--Fock calculations show that the altermagnetic superlattice supports a compensated insulating state that retains altermagnetic spin splitting and exhibits staggered real-space spin polarization. Details of these calculations are presented in the Supplemental Material~\cite{SM}. These results highlight the potential of artificial altermagnetic superlattices not only for probing real-space spin signatures but also for engineering correlated magnetic insulating states.

In summary, we have shown that an artificial superlattice converts altermagnetic spin splitting into a mesoscopic real-space spin signature.
To demonstrate the applicability of our proposal to realistic materials, we reproduce the pronounced $d$-wave spin-polarized LDOS pattern in monolayer KV$_2$Se$_2$O and V$_2$Se$_2$O superlattices, with details presented in the Supplemental Material~\cite{SM}. For these calculations, we adopt the realistic tight-binding models introduced in Ref.~\cite{xingkai2026}.
The resulting $d$-wave spin-polarized LDOS patterns could be resolved by spin-polarized STM, without the need to resolve atomic-scale magnetic sublattices, providing a more accessible route to identifying altermagnetic order.
Altermagnetic superlattices also provide a flexible and tunable platform for optically generating and manipulating local spin photocurrents, including nanoscale vortices. The proposed mesoscopic identification and optical control could be extended to other unconventional magnetic systems, such as odd-parity magnets~\cite{luo2026,songzhida2026}.

\emph{Acknowledgements.}---We thank Congjun Wu, Junwei Liu, and Fei Yang for inspiring discussions. This work is supported by the Ministry of Science and Technology, China, the New Cornerstone Foundation, the State Key Laboratory of Quantum Information Technologies and Materials, and the Hong Kong Research Grants Council through
Grants No. MOST23SC01-A, No. RFS2021-6S03, No. 6C6053-23G, No. AoE/P-701/20, AoE/P-604/25R, No. 16309223, No. 16311424, and No. 16300325. 
J.X.H. is also supported by the Hangzhou Tsientang Education Foundation. 
The authors used ChatGPT to polish the language of the manuscript.


%

\onecolumngrid
\clearpage
\begin{center}
  {\large\bfseries Supplemental Material for ``Altermagnetic Superlattice:
  Imaging Real-Space Spin Signatures''}
\end{center}

\setcounter{equation}{0}
\setcounter{section}{0}
\setcounter{figure}{0}
\setcounter{table}{0}
\setcounter{secnumdepth}{2}

\renewcommand{\theequation}{S\arabic{equation}}
\renewcommand{\thesection}{\Roman{section}}
\renewcommand{\thefigure}{S\arabic{figure}}
\renewcommand{\thetable}{\arabic{table}}
\renewcommand{\tablename}{Supplementary Table}
\renewcommand{\theHequation}{SM.\arabic{equation}}
\renewcommand{\theHsection}{SM.\arabic{section}}
\renewcommand{\theHfigure}{SM.\arabic{figure}}
\renewcommand{\theHtable}{SM.\arabic{table}}

\section{Model Hamiltonian and Wannier representation}
 \subsection{Model Hamiltonian}
 We consider a 2D $d$-wave altermagnet subject to a square electrostatic superlattice potential, described by
\begin{equation}
	H_0=H_{\mathrm{AM}}(-i\bm\nabla_{\bm r})+U(\bm r)
    \label{SM_eq_H0},
\end{equation}
where
$H_{\mathrm{AM}}(\bm k)
=(\hbar^2k^2/2m-\epsilon_0)\sigma_0
+\delta_z(k_x^2-k_y^2)\sigma_z$.
Here, $m$ is the effective mass, $\epsilon_0$ is an energy offset,
and $\delta_z$ controls the altermagnetic spin splitting.
The superlattice potential can be expanded as
$U(\bm r)=\sum_{\bm G}U_{\bm G}e^{i\bm G\cdot\bm r}$.
For a square superlattice of period $a$, we choose
\begin{equation}
	U_{\bm G}
	=U_0\sum_{\nu=\pm1}
	\left(
	\delta_{\bm G,\nu G\hat{\bm x}}
	+\delta_{\bm G,\nu G\hat{\bm y}}
	\right),
\end{equation}
where $G=2\pi/a$ and $U_0$ is real.
The resulting potential is
$U(\bm r)=2U_0[\cos(Gx)+\cos(Gy)]$.
We expand $H_0$ in the plane-wave basis as
\begin{equation}
	H_0
	=
	\frac{1}{N}
	\sum_{\bm k,\bm G,\bm G'}
	\ket{\bm k+\bm G}
	\left[
	H_{\mathrm{AM}}(\bm k+\bm G)\delta_{\bm G,\bm G'}
	+
	U_{\bm G-\bm G'}\sigma_0
	\right]
	\bra{\bm k+\bm G'},
\end{equation}
where the cell-normalized plane waves
$\braket{\bm r|\bm k+\bm G}
=A^{-1/2}e^{i(\bm k+\bm G)\cdot\bm r}$
satisfy
$\braket{\bm k'+\bm G'|\bm k+\bm G}
=N\delta_{\bm k,\bm k'}\delta_{\bm G,\bm G'}$.
Here, $A=a^2$ is the unit-cell area, and $N$ counts both superlattice unit cells and allowed $\bm k$ points in the mini-Brillouin zone under periodic boundary conditions. 
For numerical calculations, the plane-wave basis is truncated
to $\bm G=G(m_1,m_2)$ with $m_1^2+m_2^2\leq N_m^2$,
where $m_1,m_2$ are integers.
The cutoff $N_m$ is chosen to ensure convergence of the
miniband energies and wavefunctions of interest.

The Bloch wavefunctions are expanded as
\begin{equation}
	\psi_{n\bm k}(\bm r)
	=
	e^{i\bm k\cdot\bm r}u_{n\bm k}(\bm r)
	=
	\frac{1}{\sqrt{A}}
	\sum_{\bm G}c_{n\bm k}(\bm G)
	e^{i(\bm k+\bm G)\cdot\bm r},
\end{equation}
where $\psi_{n\bm k}$, $u_{n\bm k}$, and
$c_{n\bm k}(\bm G)$ are two-component spinors,
and $n$ labels the minibands.
The coefficients satisfy
$\sum_{\bm G}c_{n\bm k}^{\dagger}(\bm G)
c_{n\bm k}(\bm G)=1$.
The periodic part satisfies
$u_{n\bm k}(\bm r+\bm R)=u_{n\bm k}(\bm r)$,
where $\bm R$ is a superlattice lattice vector.
Diagonalizing $H_0$ in the plane-wave basis yields
the miniband energies $E_{n\bm k}$ and coefficients
$c_{n\bm k}(\bm G)$. 
The thermally broadened spin-polarized local density of
states (LDOS) is
\begin{equation}
	\varrho_z(\bm r,E)
	=
	\frac{1}{N}\sum_{n,\bm k}
	\psi_{n\bm k}^{\dagger}(\bm r)\sigma_z
	\psi_{n\bm k}(\bm r)
	[-f'(E_{n\bm k}-E)],
\end{equation}
where $f'(x)=\partial f(x)/\partial x$ and
$f(x)=[e^{x/(k_BT)}+1]^{-1}$ is the Fermi--Dirac distribution.

\subsection{Wannier representation}
Since $[H_0,\sigma_z]=0$, the two spin sectors are decoupled.
We construct Wannier functions independently for the two lowest
minibands with opposite spin polarizations.
Below, we suppress the band index and the spin basis vectors.
The Wannier function centered at the superlattice site $\bm R$ is
\begin{equation}
	W_{\bm R}^{s}(\bm r)
	=
	\frac{1}{N}\sum_{\bm k}
	e^{-i\bm k\cdot\bm R}\tilde\psi_{\bm k}^{s}(\bm r),
\end{equation}
where $s=+1$ ($-1$) denotes spin up (down) and
$\tilde\psi_{\bm k}^{s}(\bm r)
=e^{i\phi_s(\bm k)}\psi_{\bm k}^{s}(\bm r)$
is the Bloch wavefunction in a chosen gauge.

With the cell-normalization convention introduced above,
the Wannier functions are orthonormal over the full system,
$\braket{W_{\bm R'}^s|W_{\bm R}^s}
=\delta_{\bm R',\bm R}$.
Since $W_{\bm R}^s(\bm r)=W_{\bm 0}^s(\bm r-\bm R)$,
it is sufficient to construct $W_{\bm 0}^s(\bm r)$.

To fix the phases of the Bloch states, we project them onto
the same localized trial orbital
$g(\bm r)=\exp[-|\bm r-\bm\tau_w|^2/(2\sigma^2)]$,
where $\bm\tau_w$ and $\sigma$ denote its center and width,
respectively.
For $U_0<0$, the superlattice potential has a minimum
at the origin, so we choose $\bm\tau_w=\bm 0$.
Defining $A_s(\bm k)=\braket{\psi_{\bm k}^s|g}$,
we choose
\begin{equation}
	\tilde\psi_{\bm k}^s(\bm r)
	=
	\frac{A_s(\bm k)}{|A_s(\bm k)|}
	\psi_{\bm k}^s(\bm r),
\end{equation}
so that $\braket{\tilde\psi_{\bm k}^s|g}=|A_s(\bm k)|$.
This gauge choice ensures that the overlap between the Bloch state and the trial orbital is real and positive. Provided that the projection remains nonzero throughout the mini-Brillouin zone, it defines a smooth gauge for constructing localized Wannier functions.

The spin-up and spin-down Bloch states are related by
the spin-group symmetry $[C_2\Vert C_{4z}]$. 
Since the trial orbital satisfies
$g(C_{4z}\bm r)=g(\bm r)$, the projection gauge removes
the relative phase between symmetry-related Bloch states,
yielding
$\tilde\psi_{\bm k}^{\downarrow}(C_{4z}^{-1}\bm r)
=\tilde\psi_{C_{4z}\bm k}^{\uparrow}(\bm r)$.
The Wannier functions therefore satisfy
\begin{equation}
W_{\bm R}^{\downarrow}(C_{4z}^{-1}\bm r)
=
W_{C_{4z}\bm R}^{\uparrow}(\bm r).
\label{SM_eq_C4zW}
\end{equation}
For $\bm R=\bm0$, this gives
$W_{\bm0}^{\downarrow}(\bm r)=W_{\bm0}^{\uparrow}(C_{4z}\bm r)$. 
Using the inverse Wannier transformation
$\tilde\psi_{\bm k}^s(\bm r)
=\sum_{\bm R}e^{i\bm k\cdot\bm R}W_{\bm R}^s(\bm r)$
and neglecting contributions from higher-energy bands,
the thermally broadened spin-polarized LDOS can be written as
\begin{equation}
	\varrho_z(\bm r,E)
	\approx
	\sum_{s=\pm1}s
	\sum_{\bm R,\bm R'}
	W_{\bm R}^s(\bm r)
	[W_{\bm R'}^s(\bm r)]^*
	D_s(\bm R-\bm R';E),
\end{equation}
where $D_s(\bm d;E)=N^{-1}\sum_{\bm k} e^{i\bm k\cdot\bm d}[-f'(E_{\bm k}^s-E)]$.
Near the potential minimum at the origin, contributions from
Wannier functions centered at other lattice sites are negligible,
so we retain only the $\bm R=\bm R'=\bm0$ term.
The symmetry relation
$E_{\bm k}^{\uparrow}=E_{C_{4z}\bm k}^{\downarrow}$
implies
$D_\uparrow(\bm0;E)=D_\downarrow(\bm0;E)\equiv D(E)$.
Therefore,
\begin{equation}
	\varrho_z(\bm r,E)
	\approx
	D(E)\left[
	|W_{\bm0}^{\uparrow}(\bm r)|^2
	-
	|W_{\bm0}^{\downarrow}(\bm r)|^2
	\right].
\end{equation}
Thus, the spin-polarized LDOS near the origin is approximately
determined by the difference between the two Wannier
probability densities.
Their symmetry relation reproduces
$\varrho_z(C_{4z}\bm r,E)=-\varrho_z(\bm r,E)$,
consistent with the LDOS pattern discussed in the main text.
 
\section{Second-order optical response} 
\subsection{Single-particle density matrix dynamics}    
The system is initially in thermal equilibrium, with a single-particle density matrix diagonal in both crystal momentum and band indices. 
A spatially uniform electric field preserves the momentum-diagonal structure but can induce interband coherences.
We therefore expand the density matrix in the field-free Bloch-state basis as
\begin{equation}
	\hat\rho(t)
	=
	\frac{1}{N}
	\sum_{\bm k,m,n}
	\rho_{mn}(\bm k,t)
	\ket{\psi_{m\bm k}}\bra{\psi_{n\bm k}}.
\end{equation}

The density matrix obeys the Liouville--von Neumann equation,
\begin{equation}
	i\hbar\partial_t\hat\rho(t)
	=
	[H(t),\hat\rho(t)],
\end{equation}
where $H(t)=H_0+H_{\mathrm{int}}(t)$. 
The field-free contribution is
\begin{equation}
	[H_0,\hat\rho]
	=
	\frac{1}{N}
	\sum_{m,n,\bm k}
	\varepsilon_{mn}(\bm k)\rho_{mn}(\bm k,t)
	\ket{\psi_{m\bm k}}\bra{\psi_{n\bm k}},
\end{equation}
where $\varepsilon_{mn}(\bm k) \equiv E_{m\bm k}-E_{n\bm k}$. 
For a spatially uniform electric field,
the light--matter coupling in the length gauge is
$H_{\mathrm{int}}(t)=e\bm E(t)\cdot\hat{\bm r}$,
where $e>0$ is the elementary charge.
In the cell-normalized Bloch basis,
\begin{equation}
	\begin{aligned}
		H_{\mathrm{int}}(t)
		&=
		\frac{1}{N^2}
		\sum_{m,\bm k'}\sum_{n,\bm k}
		\ket{\psi_{m\bm k'}}
		e\bm E(t)\cdot
		\bra{\psi_{m\bm k'}}\hat{\bm r}
		\ket{\psi_{n\bm k}}
		\bra{\psi_{n\bm k}}\\
		&=
		\frac{1}{N}
		\sum_{m,\bm k'}\sum_{n,\bm k}
		\ket{\psi_{m\bm k'}}
		e\bm E(t)\cdot
		\left[
		-i\delta_{mn}\bm\nabla_{\bm k}
		\delta_{\bm k',\bm k}
		+\delta_{\bm k',\bm k}\bm\xi_{mn}(\bm k)
		\right]
		\bra{\psi_{n\bm k}}.
	\end{aligned}
\end{equation}
Here, $\bm\xi_{mn}(\bm k)$ is the Berry-connection matrix,
\begin{equation}
	\bm\xi_{mn}(\bm k)
	=
	i\int_{\Omega_{\rm cell}}d^2r\,
	u_{m\bm k}^\dagger(\bm r)
	\bm\nabla_{\bm k}u_{n\bm k}(\bm r),
\end{equation}
where $\Omega_{\rm cell}$ denotes a superlattice unit cell.
Substituting the Bloch-basis expressions for
$H_{\mathrm{int}}(t)$ and $\hat\rho(t)$
into the commutator, we obtain
\begin{equation}
	[H_{\mathrm{int}},\hat\rho]
	=
	\frac{e}{N}\bm E(t)\cdot
	\sum_{m,n,\bm k}
	\Big[
	i\bm\nabla_{\bm k}\rho_{mn}(\bm k,t)
	+
	[\bm\xi(\bm k),\rho(\bm k,t)]_{mn}
	\Big]
	\ket{\psi_{m\bm k}}\bra{\psi_{n\bm k}}.
\end{equation}
Introducing the covariant derivative
$\bm D_{\bm k}\rho
=\bm\nabla_{\bm k}\rho-i[\bm\xi,\rho]$,
we obtain the equation of motion for the density-matrix elements,
\begin{equation}\label{eq_rhokt}
	i\hbar\frac{\partial\rho_{mn}(\bm k,t)}{\partial t}
	=
	\varepsilon_{mn}(\bm k)\rho_{mn}(\bm k,t)
	+
	ie\bm E(t)\cdot
	[\bm D_{\bm k}\rho(\bm k,t)]_{mn}.
\end{equation}
The single-particle density matrix can be expanded perturbatively in powers of the electric field as $\rho(\bm k,t)=\sum_{p=0}^{\infty}\rho^{(p)}(\bm k,t)$, where $\rho^{(p)}\propto E^p$.

For monochromatic light of frequency $\omega_0$, the electric field is written as
 \begin{equation}
 	\bm E(t)
 	=
 	e^{\eta t}
 	\sum_{\omega=\pm\omega_0}
 	\bm E(\omega)e^{-i\omega t},
 \end{equation}
 where $\eta>0$ is the adiabatic switching rate and
 $\bm E(-\omega_0)=\bm E^*(\omega_0)$ for a real field. 
 Similarly, the $p$th-order density matrix can be expanded as
 \begin{equation}
 	\rho^{(p)}(\bm k,t)
 	=
 	e^{p\eta t}\sum_{\Omega}
 	\rho^{(p)}(\bm k;\Omega)e^{-i\Omega t},
 \end{equation} 
 where $\Omega$ is a sum of $p$ driving frequencies.
 Substituting these expansions into Eq.~\eqref{eq_rhokt}
 and collecting terms of order $E^p$ gives the
 frequency-domain recursion relation for $p\geq1$,
 \begin{equation}
 	\rho_{mn}^{(p)}(\bm k;\Omega)
 	=
 	\frac{ie}
 	{\hbar\Omega-\varepsilon_{mn}(\bm k)+ip\hbar\eta}
 	\sum_{\omega=\pm\omega_0}
 	\bm E(\omega)\cdot
 	\left[
 	\bm D_{\bm k}
 	\rho^{(p-1)}(\bm k;\Omega-\omega)
 	\right]_{mn}.
 \end{equation}

In the absence of an electric field, the equilibrium density
matrix is $\rho_{mn}^{(0)}(\bm k)=f_{n\bm k}\delta_{mn}$,
where $f_{n\bm k}=f(E_{n\bm k}-\mu)$ is the
Fermi--Dirac occupation and $\mu$ is the chemical potential.
Substituting this expression into the recursion relation gives
\begin{equation}
	\rho_{mn}^{(1)}(\bm k;\omega)
	=
	ie\bm E(\omega)\cdot
	\left[
	\frac{\delta_{mn}\bm\nabla_{\bm k}f_{n\bm k}}
	{\hbar\omega+i\hbar\eta}
	-i\frac{(f_{n\bm k}-f_{m\bm k})\bm\xi_{mn}(\bm k)}
	{\hbar\omega-\varepsilon_{mn}(\bm k)+i\hbar\eta}
	\right].
\end{equation} 
Applying the recursion relation once more yields second-order components at $\Omega=0,\pm2\omega_0$. The dc component ($\Omega=0$) arises from mixing opposite driving frequencies and is
\begin{equation}
	\rho_{mn}^{(2)}(\bm k;0)
	=
	\frac{-e^2}{-\varepsilon_{mn}(\bm k)+2i\hbar\eta}
	\sum_{\alpha,\beta}
	E^\alpha(\omega_0)E^\beta(-\omega_0)
	\left[
	\mathcal K_{mn}^{\alpha\beta}(\bm k;\omega_0)
	+
	\mathcal K_{mn}^{\beta\alpha}(\bm k;-\omega_0)
	\right].
\end{equation}
Explicitly, the response kernel is
\begin{equation}
	\begin{aligned}
		\mathcal{K}_{mn}^{\alpha\beta}
		(\bm{k};\omega_0)
		=&
		\frac{
			\partial_{k_\beta}\partial_{k_\alpha}
			f_{n\bm{k}}
		}{
			\hbar\omega_0+i\hbar\eta
		}
		\delta_{mn}
		-i
		\frac{
			\xi_{mn}^\beta(\bm{k})
			\partial_{k_\alpha}
			\left(
			f_{n\bm{k}}-f_{m\bm{k}}
			\right)
		}{
			\hbar\omega_0+i\hbar\eta
		}
		-i
		\frac{
			\xi_{mn}^\alpha(\bm{k})
			\partial_{k_\beta}
			\left(
			f_{n\bm{k}}-f_{m\bm{k}}
			\right)
		}{
			\hbar\omega_0
			-
			\varepsilon_{mn}(\bm{k})
			+
			i\hbar\eta
		} 
		\\
		&-i
		\frac{
			\left[
			\partial_{k_\beta}
			\varepsilon_{mn}(\bm{k})
			\right]
			\xi_{mn}^\alpha(\bm{k})
			\left(
			f_{n\bm{k}}-f_{m\bm{k}}
			\right)
		}{
			\left[
			\hbar\omega_0
			-
			\varepsilon_{mn}(\bm{k})
			+
			i\hbar\eta
			\right]^2
		}
		\\
		&- \left\{
		i\partial_{k_\beta}
		\xi_{mn}^\alpha(\bm{k})
		+ 
		\left[ \xi_{mm}^\beta(\bm{k}) -\xi_{nn}^\beta(\bm{k}) \right]\xi_{mn}^\alpha(\bm{k}) \right\}
		\frac{  f_{n\bm{k}}-f_{m\bm{k}} 
		}{
			\hbar\omega_0
			-
			\varepsilon_{mn}(\bm{k})
			+
			i\hbar\eta
		}
		\\
		&-
		\sum_{l\neq m,n}
		\Bigg[
		\frac{
			\xi_{ml}^\beta(\bm{k})
			\xi_{ln}^\alpha(\bm{k})
			\left(
			f_{n\bm{k}}-f_{l\bm{k}}
			\right)
		}{
			\hbar\omega_0
			-
			\varepsilon_{ln}(\bm{k})
			+
			i\hbar\eta
		}
		-
		\frac{
			\xi_{ml}^\alpha(\bm{k})
			\xi_{ln}^\beta(\bm{k})
			\left(
			f_{l\bm{k}}-f_{m\bm{k}}
			\right)
		}{
			\hbar\omega_0
			-
			\varepsilon_{ml}(\bm{k})
			+
			i\hbar\eta
		}
		\Bigg].
	\end{aligned}
\end{equation} 
The first and last terms describe purely intraband and interband processes, respectively, while the remaining terms involve mixed intraband--interband processes.
For the partially occupied lowest minibands considered here, the low-frequency response is dominated by the intraband term.

\subsection{Spin-density redistribution and spin photocurrent} 
The expectation value of a local single-particle operator
$\hat O(\bm r)$ is
\begin{equation}\label{eq_Ort}
	O(\bm r,t)
	=
	\operatorname{Tr}[\hat\rho(t)\hat O(\bm r)]
	=
	\frac{1}{N}\sum_{\bm k,m,n}
	\rho_{mn}(\bm k,t)
	\bra{\psi_{n\bm k}}\hat O(\bm r)
	\ket{\psi_{m\bm k}}.
\end{equation}
Since $\hat\rho(t)$ is invariant under superlattice translations,
a local operator satisfying
$\hat T_{\bm R}\hat O(\bm r)\hat T_{\bm R}^{-1}
=\hat O(\bm r+\bm R)$
has a periodic expectation value,
$O(\bm r+\bm R,t)=O(\bm r,t)$,
where $\hat T_{\bm R}$ is the translation operator.
We can therefore write
\begin{equation}
	O(\bm r,t)
	=
	\sum_{\bm G}e^{i\bm G\cdot\bm r}O_{\bm G}(t),
	\qquad
	O_{\bm G}(t)
	=
	\frac{1}{N}
	\sum_{\bm k,m,n}
	\rho_{mn}(\bm k,t)
	\bra{\psi_{n\bm k}}\hat O_{\bm G}
	\ket{\psi_{m\bm k}}.
\end{equation}
where $\hat O_{\bm G} \equiv A^{-1}\int_{\Omega_\mathrm{cell}}d^2r\, e^{-i\bm G\cdot\bm r}\hat O(\bm r)$ is the Fourier component of the operator.
Expanding $O_{\bm G}(t)$ as $O_{\bm G}(t)=\sum_{p=0}^{\infty}e^{p\eta t} \sum_{\Omega}O_{\bm G}^{(p)}(\Omega)e^{-i\Omega t}$, we obtain the $p$th-order real-space response at frequency $\Omega$,
\begin{equation}
	O^{(p)}(\bm r;\Omega)
	=
	\sum_{\bm G}e^{i\bm G\cdot\bm r}
	O_{\bm G}^{(p)}(\Omega),
	\qquad
	O_{\bm G}^{(p)}(\Omega)
	=
	\frac{1}{N}\sum_{\bm k,m,n}
	\rho_{mn}^{(p)}(\bm k;\Omega)
	\bra{\psi_{n\bm k}}\hat O_{\bm G}\ket{\psi_{m\bm k}}.
\end{equation}
Below, we focus on the second-order dc response,
corresponding to $p=2$ and $\Omega=0$.

The spin-density operator is
$\hat{\varrho}_z(\bm r)
=-e\,\delta^{(2)}(\bm r-\hat{\bm r})\sigma_z$, which satisfies
$\hat T_{\bm R}\hat{\varrho}_z(\bm r)\hat T_{\bm R}^{-1}
=\hat{\varrho}_z(\bm r+\bm R)$.
The matrix elements are
\begin{equation}
	\begin{aligned}
		\bra{\psi_{n\bm k}}\hat{\varrho}_{z,\bm G}
		\ket{\psi_{m\bm k}}
		&=
		-\frac{e}{A}\int_{\Omega_{\mathrm{cell}}}d^2r\,
		e^{-i\bm G\cdot\bm r}
		\psi_{n\bm k}^{\dagger}(\bm r)\sigma_z
		\psi_{m\bm k}(\bm r)\\
		&=
		-\frac{e}{A}\int_{\Omega_{\mathrm{cell}}}d^2r\,
		u_{n\bm k}^{\dagger}(\bm r)\sigma_z
		e^{-i\bm G\cdot\bm r}u_{m\bm k}(\bm r)
		\equiv
		-\frac{e}{A}F_{z,\bm k,nm}(\bm G).
	\end{aligned}
\end{equation}
In the periodic gauge,
$u_{m,\bm k+\bm G}(\bm r)
=e^{-i\bm G\cdot\bm r}u_{m\bm k}(\bm r)$,
the form factor can equivalently be written as
$F_{z,\bm k,nm}(\bm G)
=\bra{u_{n\bm k}}\sigma_z
\ket{u_{m,\bm k+\bm G}}_{\mathrm{u.c.}}$,
where the inner product is evaluated over a superlattice unit cell.

We denote the second-order photoinduced zero-frequency spin-density
$\delta\varrho_z(\bm r)
\equiv\varrho_z^{(2)}(\bm r;\Omega=0)$.
Its spatial distribution is
\begin{equation}
	\delta\varrho_z(\bm r)
	= \sum_{\bm G}
	\delta\varrho_{z,\bm G}e^{i\bm G\cdot\bm r},
	\qquad
	\delta\varrho_{z,\bm G}
	= \sum_{\alpha,\beta}
	\zeta^{\alpha\beta}(\bm G;\omega_0)
	E^\alpha(\omega_0)E^\beta(-\omega_0).
\end{equation}
The response coefficient is
\begin{equation}
	\zeta^{\alpha\beta}(\bm G;\omega_0)
	=
	\frac{e^3}{NA}
	\sum_{\bm k,m,n}
	\frac{F_{z,\bm k,nm}(\bm G)}
	{-\varepsilon_{mn}(\bm k)+2i\hbar\eta}
	\left[
	\mathcal K_{mn}^{\alpha\beta}(\bm k;\omega_0)
	+
	\mathcal K_{mn}^{\beta\alpha}(\bm k;-\omega_0)
	\right].
\end{equation}

The Liouville--von Neumann equation gives
\begin{equation}
	\frac{\partial}{\partial t}
	\braket{\hat{\varrho}_z(\bm r)}_t
	=
	\operatorname{Tr}\left[
	\frac{d\hat\rho(t)}{dt}
	\hat{\varrho}_z(\bm r)
	\right]
	=
	\frac{i}{\hbar}
	\operatorname{Tr}\left\{
	\hat\rho(t)
	[H(t),\hat{\varrho}_z(\bm r)]
	\right\}.
\end{equation}
Since $[H(t),\sigma_z]=0$, the spin density obeys
a source-free continuity equation.
The local spin-current operator is constructed to satisfy
\begin{equation}
	\frac{i}{\hbar}
	[H(t),\hat{\varrho}_z(\bm r)]
	=
	-\bm\nabla\cdot\hat{\bm j}_z(\bm r),
\end{equation}
which ensures
$\partial_t\langle\hat{\varrho}_z(\bm r)\rangle_t
+\bm\nabla\cdot\langle\hat{\bm j}_z(\bm r)\rangle_t=0$.
The optical-field coupling
$H_{\mathrm{int}}(t)=e\bm E(t)\cdot\hat{\bm r}$
commutes with $\hat{\varrho}_z(\bm r)$.
Thus, only the field-free Hamiltonian $H_0$
contributes to the commutator. 
To construct the current operator, we use
$\hat{\varrho}_z(\bm r)
=-e\int d^2q/(2\pi)^2\,
e^{i\bm q\cdot(\bm r-\hat{\bm r})}\sigma_z$
and the identity
$[\hat A,e^{\hat B}]
=\int_0^1d\lambda\,
e^{(1-\lambda)\hat B}[\hat A,\hat B]e^{\lambda\hat B}$.
With the velocity operator
$\hat v^\gamma=(i/\hbar)[H_0,\hat r^\gamma]$,
we obtain
\begin{equation}
	\begin{aligned}
		-\partial_{r^\gamma}\hat j_z^\gamma(\bm r)
		&=
		\frac{i}{\hbar}
		[H_0,\hat{\varrho}_z(\bm r)]\\
		&=
		-e\int\frac{d^2q}{(2\pi)^2}\,
		e^{i\bm q\cdot\bm r}
		\int_0^1d\lambda\,
		e^{-i(1-\lambda)\bm q\cdot\hat{\bm r}}
		(-iq_\gamma\hat v^\gamma)
		e^{-i\lambda\bm q\cdot\hat{\bm r}}\sigma_z.
	\end{aligned}
\end{equation}
A current operator satisfying this relation is
\begin{equation}
	\hat j_z^\gamma(\bm r)
	=
	-e\int\frac{d^2q}{(2\pi)^2}\,
	e^{i\bm q\cdot\bm r}
	\int_0^1d\lambda\,
	e^{-i(1-\lambda)\bm q\cdot\hat{\bm r}}
	\hat v^\gamma
	e^{-i\lambda\bm q\cdot\hat{\bm r}}\sigma_z,
\end{equation}
which satisfies
$\hat T_{\bm R}\hat j_z^\gamma(\bm r)
\hat T_{\bm R}^{-1}
=\hat j_z^\gamma(\bm r+\bm R)$. 
The matrix elements are
\begin{equation}
	\begin{aligned}
		\bra{\psi_{n\bm k}}\hat j_{z,\bm G}^\gamma
		\ket{\psi_{m\bm k}}
		&=
		\frac{1}{A}\int_{\Omega_{\mathrm{cell}}}d^2r\,
		e^{-i\bm G\cdot\bm r}
		\bra{\psi_{n\bm k}}\hat j_z^\gamma(\bm r)
		\ket{\psi_{m\bm k}}\\
		&=
		-\frac{e}{NA}\int_0^1d\lambda\,
		\bra{\psi_{n\bm k}}
		e^{-i(1-\lambda)\bm G\cdot\hat{\bm r}}
		\hat v^\gamma
		e^{-i\lambda\bm G\cdot\hat{\bm r}}\sigma_z
		\ket{\psi_{m\bm k}}\\
		&=
		-\frac{e}{A}\int_0^1d\lambda\,
		\bra{u_{n\bm k}}
		\hat v^\gamma(\bm q_\lambda)\sigma_z
		\ket{u_{m,\bm k+\bm G}}_{\mathrm{u.c.}}
		\equiv
		-\frac{e}{A}M^\gamma_{z,\bm k,nm}(\bm G),
	\end{aligned}
\end{equation}
where $\bm q_\lambda=\bm k+(1-\lambda)\bm G$.
Here we use the periodic gauge introduced above and
the Bloch velocity
$\hat v^\gamma(\bm q)
=e^{-i\bm q\cdot\hat{\bm r}}\hat v^\gamma
e^{i\bm q\cdot\hat{\bm r}}
=\hbar^{-1}\partial_{q_\gamma}H_0(\bm q)$,
where
$H_0(\bm q)
=e^{-i\bm q\cdot\hat{\bm r}}H_0
e^{i\bm q\cdot\hat{\bm r}}$
is the superlattice Bloch Hamiltonian.
The current form factor is therefore
\begin{equation}
	M^\gamma_{z,\bm k,nm}(\bm G)
	=
	\frac{1}{\hbar}\int_0^1d\lambda\,
	\bra{u_{n\bm k}}
	\left.
	\partial_{q_\gamma}H_0(\bm q)
	\right|_{\bm q=\bm q_\lambda}
	\sigma_z
	\ket{u_{m,\bm k+\bm G}}_{\mathrm{u.c.}}.
\end{equation}
Since $H_0(\bm q)$ is quadratic in $\bm q$,
the $\lambda$ integral can be evaluated analytically.
The resulting expression is used in numerical calculations.

We denote the induced dc spin photocurrent by
$j_z^\gamma(\bm r)
\equiv j_z^{(2),\gamma}(\bm r;\Omega=0)$.
Its spatial distribution is
\begin{equation}
	j_z^\gamma(\bm r)
	=
	\sum_{\bm G}
	j_{z,\bm G}^\gamma e^{i\bm G\cdot\bm r},
	\qquad
	j_{z,\bm G}^\gamma
	=
	\sum_{\alpha,\beta}
	\sigma^{\gamma\alpha\beta}(\bm G;\omega_0)
	E^\alpha(\omega_0)E^\beta(-\omega_0).
\end{equation}
The second-order dc response coefficient is
\begin{equation}
	\sigma^{\gamma\alpha\beta}(\bm G;\omega_0)
	=
	\frac{e^3}{NA}
	\sum_{\bm k,m,n}
	\frac{M_{z,\bm k,nm}^\gamma(\bm G)}
	{-\varepsilon_{mn}(\bm k)+2i\hbar\eta}
	\left[
	\mathcal K_{mn}^{\alpha\beta}(\bm k;\omega_0)
	+
	\mathcal K_{mn}^{\beta\alpha}(\bm k;-\omega_0)
	\right].
\end{equation}

The continuity equation holds order by order in the electric field.
Substituting the frequency and reciprocal-space expansions
into the second-order continuity equation and selecting
the $\Omega=0$ component, we obtain
\begin{equation}
	2\eta\,\delta\varrho_{z,\bm G}
	+
	iG_\gamma j_{z,\bm G}^\gamma
	=0.
\end{equation}
Here, the factor $2\eta$ arises from the time derivative
of the second-order adiabatic factor $e^{2\eta t}$.
Consequently, the corresponding response coefficients satisfy
\begin{equation}
	2\eta\,\zeta^{\alpha\beta}(\bm G;\omega_0)
	+
	iG_\gamma
	\sigma^{\gamma\alpha\beta}(\bm G;\omega_0)
	=0.
\end{equation}
This conservation relation is verified numerically
as a consistency check of the calculations.
 
\section{Symmetry constraints on optical responses}
\subsection{General transformation relations}
In the absence of an optical field, $H_0$ is invariant
under any operation $P\in\mathcal G$, where
$\mathcal G=[E\Vert\mathcal H]+[C_2\Vert C_{4z}\mathcal H]$.
Here, $\mathcal H$ is the spatial subgroup generated by
$C_{2x}$, $C_{2z}$, and inversion $I$, and $C_2$ denotes a twofold spin rotation about an axis
perpendicular to $z$.
The position states and the spin operator transform under
the symmetry operation $P=[R_s\Vert R_r]$ as
$\hat P\ket{\bm r}=\ket{R_r\bm r}$
and $\hat P^{-1}\sigma_z\hat P=\chi_{R_s}\sigma_z$,
respectively.
Here, $\chi_{R_s}=+1$ for $R_s=E$ and
$\chi_{R_s}=-1$ for $R_s=C_2$. 
The local spin-density and spin-current operators
therefore transform as
\begin{equation}
	\hat P^{-1}\hat{\varrho}_z(\bm r)\hat P
	=
	\chi_{R_s}\hat{\varrho}_z(R_r^{-1}\bm r),
	\qquad
	\hat P^{-1}\hat{\bm j}_z(\bm r)\hat P
	=
	\chi_{R_s}R_r\hat{\bm j}_z(R_r^{-1}\bm r).
\end{equation}
The corresponding distributions in the transformed system are
\begin{equation}
	\begin{aligned}
		\delta\varrho_z'(\bm r)
		&\equiv
		\operatorname{Tr}\left[
		\hat P\hat\rho_{\bm E}^{(2)}(0)\hat P^{-1}
		\hat{\varrho}_z(\bm r)
		\right]
		=
		\chi_{R_s}\delta\varrho_z(R_r^{-1}\bm r),\\
		\bm j_z'(\bm r)
		&\equiv
		\operatorname{Tr}\left[
		\hat P\hat\rho_{\bm E}^{(2)}(0)\hat P^{-1}
		\hat{\bm j}_z(\bm r)
		\right]
		=
		\chi_{R_s}R_r\bm j_z(R_r^{-1}\bm r).
	\end{aligned}
\end{equation}
Here, $\hat\rho_{\bm E}^{(2)}(0)$ denotes the second-order
density-matrix response at $\Omega=0$ under the driving field
$\bm E(t)$.
Below, we restrict the spatial coordinate to the
two-dimensional plane, $\bm r=(x,y,0)$.

The operation $[E\Vert C_{2z}]$ relates systems driven
by opposite electric fields $\bm E(t)$ and $-\bm E(t)$.
Their responses satisfy
$\delta\varrho_{z,-\bm E}(\bm r)
=\delta\varrho_{z,\bm E}(-\bm r)$ and
$\bm j_{z,-\bm E}(\bm r)
=-\bm j_{z,\bm E}(-\bm r)$.
Since the second-order dc density matrix is quadratic
in the electric field, we have
$\hat\rho_{\bm E}^{(2)}(0)=\hat\rho_{-\bm E}^{(2)}(0)$.
Thus, for any light polarization,
\begin{equation}
	\delta\varrho_z(\bm r)=\delta\varrho_z(-\bm r),
	\qquad
	\bm j_z(\bm r)=-\bm j_z(-\bm r).
\end{equation}
The dc spin photocurrent averaged over a superlattice
unit cell therefore vanishes.  

The spin-group operation $[C_2\Vert C_{4z}]$
relates two systems driven by $\bm E(t)$ and
$C_{4z}\bm E(t)$, respectively. Therefore,
\begin{equation}
	\delta\varrho_{z,C_{4z}\bm E}(\bm r)
	=
	-\delta\varrho_{z,\bm E}(C_{4z}^{-1}\bm r),
	\qquad
	\bm j_{z,C_{4z}\bm E}(\bm r)
	=
	-C_{4z}\bm j_{z,\bm E}(C_{4z}^{-1}\bm r).
\end{equation}
Thus, the spin-density and spin-current textures induced by
$C_{4z}\bm E(t)$ are obtained from those induced by $\bm E(t)$
through a $\pi/2$ spatial rotation and an overall sign reversal.

Illumination generally reduces the symmetry of the system.
If the second-order dc density matrix is invariant under
$P=[R_s\Vert R_r]$, such that
$\hat P\hat\rho_{\bm E}^{(2)}(0)\hat P^{-1}
=\hat\rho_{\bm E}^{(2)}(0)$,
the responses satisfy
\begin{equation}
	\delta\varrho_z(\bm r)
	=
	\chi_{R_s}\delta\varrho_z(R_r^{-1}\bm r),
	\qquad
	\bm j_z(\bm r)
	=
	\chi_{R_s}R_r\bm j_z(R_r^{-1}\bm r).
\end{equation}
Using the chain rule and the orthogonality of the
three-dimensional spatial representation matrix $R_r$,
the divergence and curl obey
\begin{equation}
	\begin{aligned}
		[\bm\nabla\cdot\bm j_z](\bm r)
		&=
		\chi_{R_s}
		[\bm\nabla\cdot\bm j_z](R_r^{-1}\bm r),\\
		[\bm\nabla\times\bm j_z](\bm r)
		&=
		\chi_{R_s}\det(R_r)R_r
		[\bm\nabla\times\bm j_z](R_r^{-1}\bm r).
	\end{aligned}
\end{equation}
These relations constrain the spatial distribution of
spin-current sources, sinks, and circulation.

\subsection{Linearly polarized light}  
For linearly polarized light along either the $\hat{\bm x}$
or $\hat{\bm y}$ direction, the second-order dc response
is invariant under $[E\Vert C_{2x}]$ and $[E\Vert C_{2y}]$.
These operations preserve or reverse the driving field,
leaving its quadratic response unchanged. Thus,
\begin{equation}
	\begin{aligned}
		\delta\varrho_z(\bm r)
		&=
		\delta\varrho_z(C_{2x}\bm r)
		=
		\delta\varrho_z(C_{2y}\bm r),\\
		\bm j_z(\bm r)
		&=
		C_{2x}\bm j_z(C_{2x}\bm r)
		=
		C_{2y}\bm j_z(C_{2y}\bm r).
	\end{aligned}
\end{equation}
The density response $\delta\varrho_z(x,y)$ is therefore
even in both $x$ and $y$.
The spin current on each coordinate axis is parallel to that axis.
The out-of-plane component of the spin-current curl satisfies
\begin{equation}
	[\bm\nabla\times\bm j_z]_z(\bm r)
	=
	-[\bm\nabla\times\bm j_z]_z(C_{2x}\bm r)
	=
	-[\bm\nabla\times\bm j_z]_z(C_{2y}\bm r),
\end{equation}
and is therefore odd in both $x$ and $y$. Its integral therefore vanishes over the symmetric region $A$
defined in the main text.

For linearly polarized light along either diagonal direction
$\hat{\bm x}\pm\hat{\bm y}$, the second-order dc response
is invariant under $[C_2\Vert C_{2,[110]}]$ and
$[C_2\Vert C_{2,[1\bar{1}0]}]$. Therefore,
\begin{equation}
	\begin{aligned}
		\delta\varrho_z(\bm r)
		&=
		-\delta\varrho_z(C_{2,[110]}\bm r)
		=
		-\delta\varrho_z(C_{2,[1\bar{1}0]}\bm r),\\
		\bm j_z(\bm r)
		&=
		-C_{2,[110]}\bm j_z(C_{2,[110]}\bm r)
		=
		-C_{2,[1\bar{1}0]}\bm j_z(C_{2,[1\bar{1}0]}\bm r).
	\end{aligned}
\end{equation}
Thus, the density response changes sign under reflection
across either diagonal and vanishes along $x=\pm y$.
The spin current is perpendicular to each diagonal:
it is parallel to $\hat{\bm x}-\hat{\bm y}$ on $x=y$
and to $\hat{\bm x}+\hat{\bm y}$ on $x=-y$.
The spin-current divergence satisfies
\begin{equation}
	[\bm\nabla\cdot\bm j_z](\bm r)
	=
	-[\bm\nabla\cdot\bm j_z](C_{2,[110]}\bm r)
	=
	-[\bm\nabla\cdot\bm j_z](C_{2,[1\bar{1}0]}\bm r).
\end{equation} 
It therefore vanishes along both diagonals, and its integral
vanishes over the symmetric region $A$ defined in the main text. 

\subsection{Circularly polarized light} 
For circularly polarized light, the complex electric-field
amplitude is
$\bm E_\lambda(\omega_0)
=E_0(\hat{\bm x}+i\lambda\hat{\bm y})/\sqrt{2}$,
where $\lambda=\pm1$ labels the two circular polarizations. 
The corresponding light intensity is $I=2c\varepsilon_0E_0^2$.
For $\lambda=+1$, the field rotates from
$+\hat{\bm x}$ toward $+\hat{\bm y}$ as time increases;
$\lambda=-1$ gives the opposite sense of rotation. 

\begin{figure*}[htbp]
		\centering
		\includegraphics[width=0.45\linewidth]{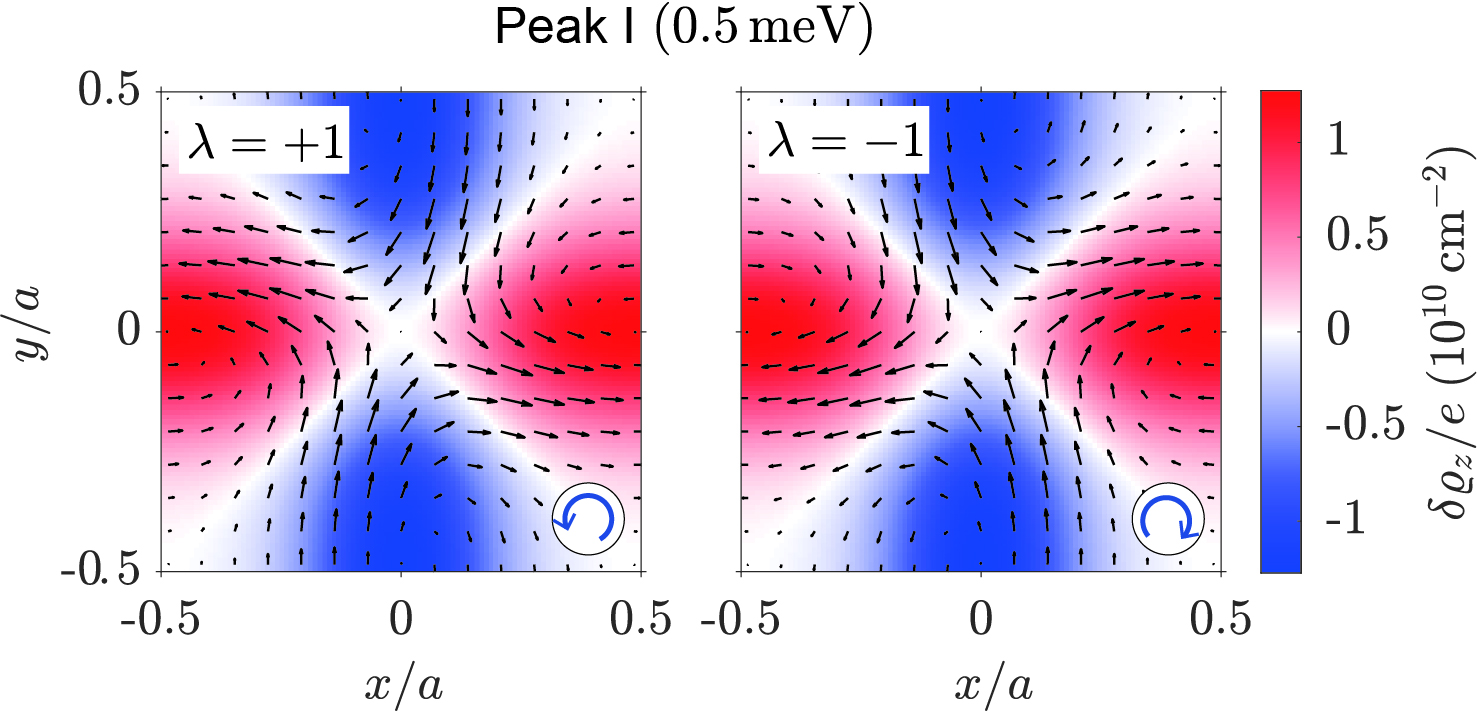}
		\caption{
            Induced spin density $\delta\varrho_z/e$ (color map) and spin photocurrent $\bm j_z/e$ (arrows) within one supercell under spatially uniform, normally incident circularly polarized light with $\lambda=+1$ (left panel) and $\lambda=-1$ (right panel). The photon energy is $\hbar\omega_0=0.5~\mathrm{meV}$.
            The circular arrows in the insets indicate the light polarization.
            Model parameters, energy broadening, and illumination intensity are the same as those in Fig.~4 of the main text.
		}  
		\label{SM_Fig1}
	\end{figure*}

A fourfold rotation changes $\bm E_\lambda(\omega_0)$
only by an overall phase,
$C_{4z}\bm E_\lambda(\omega_0)
=-i\lambda\bm E_\lambda(\omega_0)$,
leaving the second-order dc response invariant under
$[C_2\Vert C_{4z}]$.
Consequently,
\begin{equation}
        \delta\varrho_z(\bm r)
		=
		-\delta\varrho_z(C_{4z}^{-1}\bm r),\qquad
		\bm j_z(\bm r)
		=
		-C_{4z}\bm j_z(C_{4z}^{-1}\bm r).
\end{equation}
Thus, the induced spin-density and spin-current textures
are invariant under a $\pi/2$ spatial rotation combined
with an overall sign reversal.
The divergence and out-of-plane curl satisfy
\begin{equation}
	\begin{aligned}
		[\bm\nabla\cdot\bm j_z](\bm r)
		&=
		-[\bm\nabla\cdot\bm j_z](C_{4z}^{-1}\bm r),\\
		[\bm\nabla\times\bm j_z]_z(\bm r)
		&=
		-[\bm\nabla\times\bm j_z]_z(C_{4z}^{-1}\bm r).
	\end{aligned}
\end{equation}
Both quantities vanish at the origin.
Their integrals over the symmetric region $A$
defined in the main text also vanish,
giving $\mathcal J_{\rm div}=\mathcal J_{\rm curl}=0$.
Near the origin, symmetry constrains the spin current to 
$\bm j_z(x,y)
=
\begin{pmatrix}
	c_1 & c_2\\
	c_2 & -c_1
\end{pmatrix}
\begin{pmatrix}
	x\\y
\end{pmatrix}
+O(r^3)$, 
where $c_1$ and $c_2$ are real.
For $c_1^2+c_2^2\neq0$, the current Jacobian at the origin
has eigenvalues $\pm\sqrt{c_1^2+c_2^2}$,
so the spin current exhibits a saddle-point pattern
near the origin, as illustrated in Fig.~\ref{SM_Fig1}. 

The two circular polarizations $\lambda=\pm1$ are related
by the spin-group operation $[E\Vert M_y]$, with
$M_y\bm E_\lambda(t)=\bm E_{-\lambda}(t)$,
where $M_y(x,y)=(x,-y)$.
Their second-order dc responses therefore satisfy
\begin{equation}
	\delta\varrho_{z,-\lambda}(\bm r)
	=\delta\varrho_{z,\lambda}(M_y\bm r),
	\qquad
	\bm j_{z,-\lambda}(\bm r)
	=M_y\bm j_{z,\lambda}(M_y\bm r).
\end{equation}
The two response patterns are therefore mirror images
of each other across the $x$ axis, as shown in
Fig.~\ref{SM_Fig1}.
\section{\NoCaseChange{KV$_2$Se$_2$O} and \NoCaseChange{V$_2$Se$_2$O} superlattices}

\begin{figure*}[htbp]
    \centering
    \includegraphics[width=0.9\linewidth]{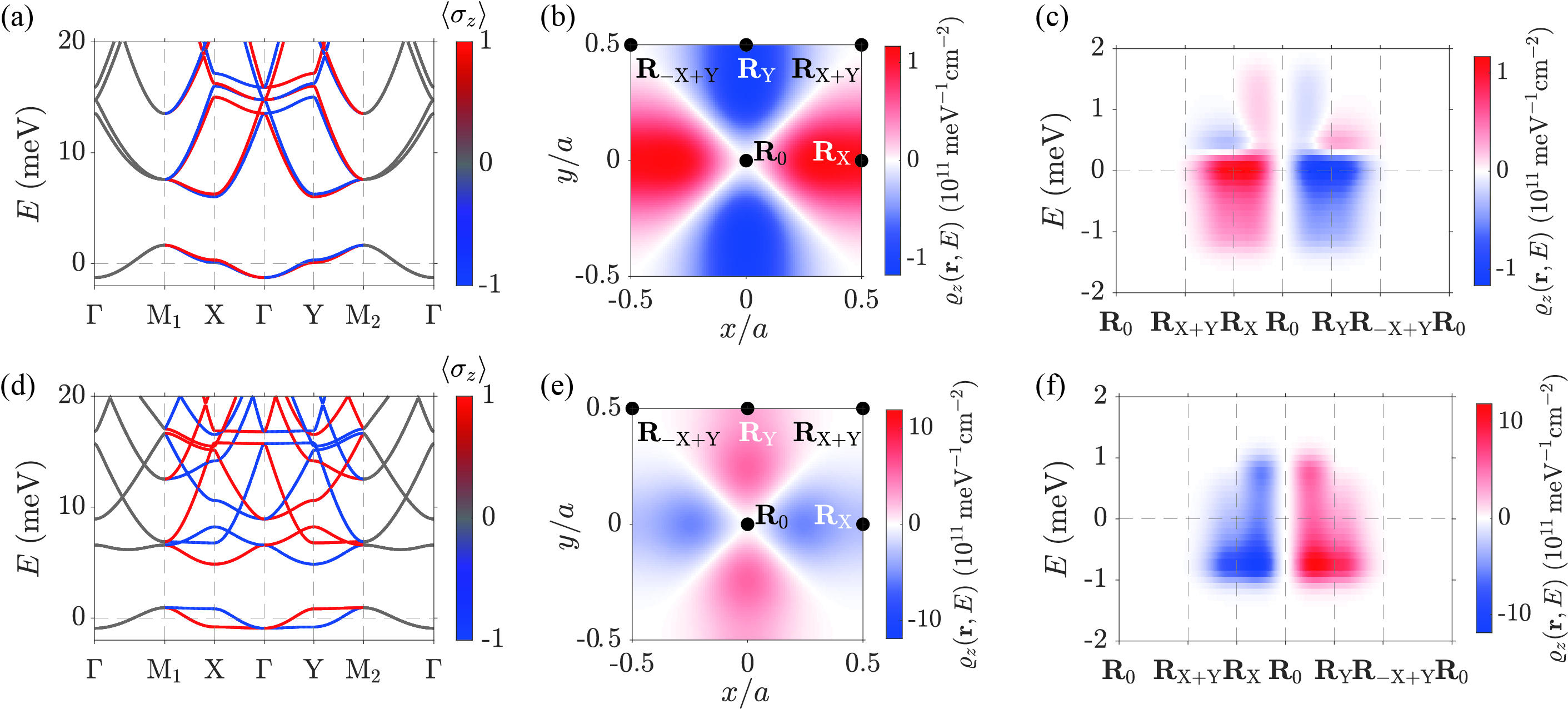} 
    \caption{ (a),(d) Minibands of monolayer KV$_2$Se$_2$O and V$_2$Se$_2$O superlattices, respectively, along a high-symmetry path in the mini-Brillouin zone.
    (b),(e) Spatial distribution of the spin-polarized local density of states, $\varrho_z(\bm r,E)$, at $E=0$.
    The black dots mark the high-symmetry points in real space.
    (c),(f) Energy dependence of $\varrho_z(\bm r,E)$ along the real-space path connecting the high-symmetry points
    marked in (b) and (e), respectively.
    }
    \label{SM_Fig2}
\end{figure*}

In this section, we show the miniband structures and spin-polarized LDOS of monolayer KV$_2$Se$_2$O and
V$_2$Se$_2$O superlattices (Fig.~\ref{SM_Fig2}).
Both materials exhibit characteristic $d$-wave altermagnetic order and are described by the realistic tight-binding model introduced in Ref.~\cite{SMxingkai2026}.
Spin-orbit coupling is included.
We introduce an electrostatic superlattice potential with strength $U_0=-3\,\mathrm{meV}$ and period $a=9\,\mathrm{nm}$.
Energies are measured relative to $-1.5142\,\mathrm{eV}$ and $-0.9104\,\mathrm{eV}$ in their respective original tight-binding models. 
In both materials, isolated, nearly flat minibands with $d$-wave altermagnetic spin splitting form near the band bottom, giving rise to a $d$-wave spin-polarized LDOS with opposite signs along the $\bm R_0$--$\bm R_{\mathrm X}$
and $\bm R_0$--$\bm R_{\mathrm Y}$ paths.
Compared with KV$_2$Se$_2$O, V$_2$Se$_2$O exhibits larger miniband spin splitting and a larger magnitude of the spin-polarized LDOS.
\section{Interaction-driven magnetic order}
\begin{figure}[t]
\centering 
\includegraphics[width=\columnwidth]{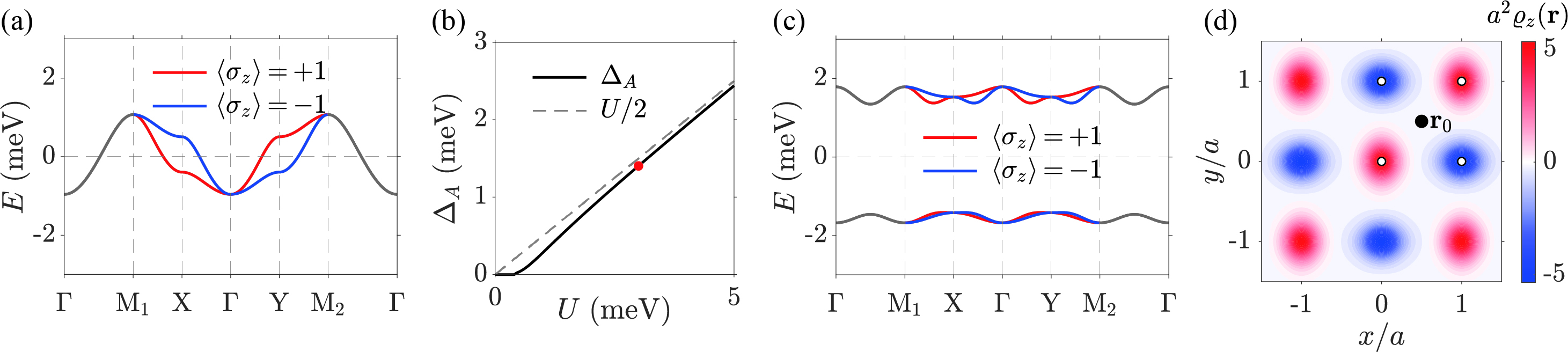}
\caption{
(a) Tight-binding bands constructed in the Wannier basis.
(b) Self-consistent order parameter $\Delta_A$ as a function of the Hubbard repulsion $U$. The red dot marks $U=3\,\mathrm{meV}$.
(c) HF bands of the self-consistent state at
$U=3\,\mathrm{meV}$. 
(d) Real-space spin density of the self-consistent state at $U=3\,\mathrm{meV}$. 
The black dot marks the plaquette center $\bm r_0=(a/2,a/2)$.}
\label{SM_Fig3}
\end{figure}

In this section, we return to the continuum model in Eq.~\eqref{SM_eq_H0}
and study interaction effects in its two lowest nearly flat minibands.
Since $H_0$ is separable in $x$ and $y$, the tight-binding Hamiltonian in the corresponding Wannier basis contains
only axial hoppings and takes the form
\begin{equation}
H_t = \sum_i\sum_{r\geq 1}
\left(
\hat c_i^\dagger T_{rx}\hat c_{i+r\hat{\bm x}}
+\hat c_i^\dagger T_{ry}\hat c_{i+r\hat{\bm y}}
+\mathrm{H.c.}
\right),
\end{equation}
where $i=(i_x,i_y)$ labels a superlattice site at
$\bm R_i=a(i_x,i_y)$, and
$\hat c_i=(\hat c_{i\uparrow},\hat c_{i\downarrow})^T$.
The common onsite energy is set to zero.
Spin conservation and the spin-group symmetry
$[C_2\Vert C_{4z}]$ constrain the hopping matrices to
\begin{equation}
T_{rx}
=
\begin{pmatrix}
h_r^+&0\\
0&h_r^-
\end{pmatrix},
\qquad
T_{ry}
=
\begin{pmatrix}
h_r^-&0\\
0&h_r^+
\end{pmatrix},
\end{equation}
where the hopping amplitudes $h_r^\pm$ are real due to inversion symmetry.
We extract the axial hopping amplitudes for $r=1,2,3$ by Fourier transforming the lowest spin-up miniband dispersion calculated from Eq.~\eqref{SM_eq_H0}.
The resulting amplitudes are listed in Table~\ref{SM_tab1}.
In momentum space, the hopping Hamiltonian reads
\begin{equation}
H_t=\sum_{\bm k,s}
\epsilon_s(\bm k)
\hat c_{\bm ks}^\dagger\hat c_{\bm ks}.
\end{equation}
where $\epsilon_\uparrow(\bm k)
=2\sum_{r=1}^{3}\left[
h_r^+\cos(rk_xa)+h_r^-\cos(rk_ya)\right]$ and $\epsilon_\downarrow(k_x,k_y)
=\epsilon_\uparrow(k_y,k_x)$.  
The resulting tight-binding band structure is shown in
Fig.~\ref{SM_Fig3}(a).

\begin{table}[htbp]
\centering
\caption{Axial Wannier hopping amplitudes extracted from the minibands in Fig.~2 of the main text.}
\label{SM_tab1}
\begin{tabular}{rrrrrr}
\toprule
$h_1^+$ (meV) & $h_1^-$ (meV) &
$h_2^+$ (meV) & $h_2^-$ (meV) &
$h_3^+$ (meV) & $h_3^-$ (meV)\\
\midrule
$-0.141251$ & $-0.364120$ & $0.004637$ & $0.023527$
& $-0.000243$ & $-0.002458$\\
\bottomrule
\end{tabular}
\end{table}

To investigate magnetic ordering at half filling,
we include an onsite repulsion,
\begin{equation}
H=H_t+U\sum_i\hat n_{i\uparrow}\hat n_{i\downarrow},
\qquad U>0,\qquad N_e/N=1,
\end{equation}
where $\hat n_{is}=\hat c_{is}^\dagger\hat c_{is}$, and $N_e$ and $N$ denote the numbers of electrons and superlattice sites, respectively.
Within the Hartree--Fock (HF) approximation, the mean-field Hamiltonian becomes
\begin{equation}
H_{\rm HF}=H_t+U\sum_i\hat c_i^\dagger
\left(\frac{n_i}{2}\sigma_0-\bm m_i\cdot\bm\sigma\right)\hat c_i
-U\sum_i\left(\frac{n_i^2}{4}-|\bm m_i|^2\right),
\label{SM_eq_H_HF}
\end{equation} 
Here $n_i$ and $\bm m_i$ denote the local occupation and magnetization, respectively, and are determined self-consistently from
\begin{equation}
\sum_i n_i
=\sum_i\langle\hat c_i^\dagger\hat c_i\rangle=N_e,
\qquad
\bm m_i
=\frac12\langle\hat c_i^\dagger\bm\sigma\hat c_i\rangle.
\label{SM_eq_HF}
\end{equation}
In the following, we work at zero temperature unless otherwise stated.
We consider two collinear ansatzes: a uniform ferromagnet (FM), $\bm m_i=m_F\hat{\bm z}$, and a compensated checkerboard state, $\bm m_i=\eta_i m_A\hat{\bm z}$, where $\eta_i=(-1)^{i_x+i_y}$.
For both candidates, we assume a uniform density $n_i=1$ at half filling and define the order parameters $\Delta_{A,F}=Um_{A,F}$, with $0\leq m_{A,F}\leq1/2$.

We first consider the uniform FM ansatz with $n_i=1$ and
$\bm m_i=m_F\hat{\bm z}$. At zero temperature and half filling,
the HF free energy per superlattice site reads
\begin{equation}
F_{F_z}(\Delta_F)
=\frac U4+\frac{\Delta_F^2}{U}
+\frac1N\sum_{\bm k\in\mathrm{BZ}}
\Big[
(\epsilon_\uparrow(\bm k)-\Delta_F)f_\uparrow(\bm k)
+(\epsilon_\downarrow(\bm k)+\Delta_F)f_\downarrow(\bm k)
\Big],
\end{equation}
where $\Delta_F=Um_F$ and
$f_s(\bm k)
=\Theta[\mu-\epsilon_s(\bm k)+s\Delta_F]$.
Using Eq.~\eqref{SM_eq_HF}, $\mu$ and $\Delta_F$ are determined self-consistently from
\begin{equation}
1=\frac1N\sum_{\bm k\in\mathrm{BZ},s}
f_s(\bm k),
\qquad
\Delta_F
=\frac{U}{2N}\sum_{\bm k\in\mathrm{BZ},s}
s f_s(\bm k). 
\end{equation}

For a fully spin-polarized self-consistent solution, the spin-up band is completely filled and the down-spin band
is empty, giving $m_F=1/2$ and $\Delta_F=U/2$.
Since $N^{-1}\sum_{\bm k\in\mathrm{BZ}}
\epsilon_\uparrow(\bm k)=0$, the free energy per superlattice site is
\begin{equation}
F_{F_z}^{\rm sat}
=\frac U4+\frac U4-\frac U2=0.
\end{equation}
The two spin dispersions have the same energy range
$[\epsilon_{\min},\epsilon_{\max}]$.
Full spin polarization therefore requires
$\epsilon_{\max}-U/2\leq\epsilon_{\min}+U/2$, or
$U\geq\epsilon_{\max}-\epsilon_{\min}$.
For nearest-neighbor hopping, with $t_\pm=-h_1^\pm>0$,
this becomes $U\geq4(t_++t_-)$.

We next consider the compensated checkerboard state.
The order divides the superlattice into two sublattices, $A$ ($\eta_i=+1$) and $B$ ($\eta_i=-1$).
The resulting magnetic periodicity folds the original Brillouin zone into the magnetic Brillouin zone (MBZ).
In the sublattice basis
$\hat\Psi_{\bm ks}
=(\hat c_{A\bm ks},\hat c_{B\bm ks})^T$,
the HF Hamiltonian at half filling reads 
\begin{equation}
\begin{aligned}
H_{\rm HF}^{A}
&=
\sum_{\bm k\in\mathrm{MBZ},s}
\hat\Psi_{\bm ks}^{\dagger}
\mathcal H_{A,s}(\bm k)
\hat\Psi_{\bm ks}
+N\left(\frac U4+\frac{\Delta_A^2}{U}\right),\\
&\mathcal H_{A,s}(\bm k)
=
d_s(\bm k)\tau_0+b_s(\bm k)\tau_x
-s\Delta_A\tau_z.
\end{aligned} 
\end{equation}
Here, $\tau_\mu$ acts in sublattice space and
$s=+1$ ($-1$) for spin up (down).
$b_s(\bm k)$ and $d_s(\bm k)$ describe
intersublattice and intrasublattice hoppings, 
\begin{equation}
\begin{aligned} 
b_\uparrow(\bm k)
&=2\sum_{\substack{r\geq1, r\ \mathrm{odd}}}
\left[h_r^+\cos(rk_xa)+h_r^-\cos(rk_ya)\right],\nonumber\\
d_\uparrow(\bm k)
&=2\sum_{\substack{r\geq1, r\ \mathrm{even}}}
\left[h_r^+\cos(rk_xa)+h_r^-\cos(rk_ya)\right].
\end{aligned}
\end{equation}
The down-spin functions are obtained by interchanging
$h_r^+$ and $h_r^-$.  
The corresponding single-particle energies are
\begin{equation}
E_{s\pm}^{A}(\bm k)
=d_s(\bm k)
\pm\sqrt{b_s^2(\bm k)+\Delta_A^2}.
\end{equation}
In the presence of momentum-dependent $d_s(\bm k)$,
the indirect gap is generally different from $2\Delta_A$.
At zero temperature, the occupation factors are
$f_{s\pm}(\bm k)
=\Theta[\mu-E_{s\pm}^{A}(\bm k)]$.
Using Eq.~\eqref{SM_eq_HF}, we obtain the
particle-number constraint and self-consistency equation
\begin{equation}
\begin{aligned}
1&=\frac1N
\sum_{\bm k\in\mathrm{MBZ},s}
\left[f_{s-}(\bm k)+f_{s+}(\bm k)\right],\\
\Delta_A
&=\frac{U}{2N}
\sum_{\bm k\in\mathrm{MBZ},s}
\frac{\Delta_A}{\sqrt{b_s^2(\bm k)+\Delta_A^2}}
\left[f_{s-}(\bm k)-f_{s+}(\bm k)\right].
\end{aligned}
\label{SM_eq_HF_A}
\end{equation} 
The zero-temperature HF free energy per superlattice site is
\begin{equation}
F_A(\Delta_A)
=\frac U4+\frac{\Delta_A^2}{U}
+\frac1N
\sum_{\bm k\in\mathrm{MBZ},s}
\left[
E_{s-}^{A}(\bm k)f_{s-}(\bm k)
+
E_{s+}^{A}(\bm k)f_{s+}(\bm k)
\right].
\label{SM_eq_FA}
\end{equation}

In particular, for an insulating solution at zero temperature, both lower bands are filled and both upper bands are empty, i.e., $f_{s-}(\bm k)=1$ and $f_{s+}(\bm k)=0$.
Equation~\eqref{SM_eq_FA} then reduces to
\begin{equation}
F_A(\Delta_A)
=\frac U4+\frac{\Delta_A^2}{U}
-\frac2N\sum_{\bm k\in\mathrm{MBZ}}
\sqrt{b_\uparrow^2(\bm k)+\Delta_A^2}. 
\end{equation}
For $\Delta_A\neq0$, minimizing this free energy yields
\begin{equation}
1=\frac U{N}\sum_{\bm k\in\mathrm{MBZ}}
\frac{1}{\sqrt{b_\uparrow^2(\bm k)+\Delta_A^2}}.
\end{equation}
This equation implies $\Delta_A\leq U/2$.
Using the Cauchy--Schwarz inequality, we further obtain
\begin{equation}
F_A(\Delta_A)
\leq\frac{\Delta_A^2}{U}-\frac U4
\leq0.
\end{equation}
For nonzero intersublattice hopping, $\Delta_A<U/2$ and hence
$F_A<0$. Thus the insulating checkerboard solution has lower
energy than the fully spin-polarized FM solution whenever
both solutions exist.

The general solutions within the checkerboard ansatz are obtained self-consistently from Eq.~\eqref{SM_eq_HF_A}, and the
corresponding free energies are evaluated using Eq.~\eqref{SM_eq_FA}. 
Figure~\ref{SM_Fig3}(b) shows the resulting order parameter $\Delta_A$ as a function of $U$, with checkerboard order emerging near  $U\approx 0.4\,\mathrm{meV}$. 
A nonzero ordering threshold can arise at zero temperature because the even-range hopping contribution $d_s(\bm k)$ breaks perfect nesting.
Moreover, the onset of magnetic order, characterized by a nonzero $\Delta_A$, does not necessarily coincide with the opening of a positive indirect gap.
In the strong-coupling limit, $m_A\to1/2$ and
$\Delta_A/U\to1/2$.
Figure~\ref{SM_Fig3}(c) shows the HF bands at
$U=3\,\mathrm{meV}$, with a self-consistent order parameter $\Delta_A\approx1.4\,\mathrm{meV}$ and an indirect gap of approximately $2.76\,\mathrm{meV}$.
The reconstructed bands retain altermagnetic spin splitting, so this checkerboard solution describes an altermagnetic insulator.

Finally, we examine the real-space spin density of the self-consistent checkerboard state. Summing over all occupied states, we express it in the Wannier basis as
\begin{equation}
\varrho_z(\bm r)
=\sum_{s=\pm1}s
\sum_{\bm R,\bm R'}
W_{\bm R}^{s}(\bm r)
[W_{\bm R'}^{s}(\bm r)]^*
\langle
\hat c_{\bm R's}^\dagger\hat c_{\bm Rs}
\rangle_{\rm HF}.
\end{equation}
Figure~\ref{SM_Fig3}(d) shows the resulting real-space spin density at $U=3\,\mathrm{meV}$.
To understand its spatial structure, we neglect the overlap between Wannier orbitals centered at different superlattice sites and obtain 
\begin{equation} 
\varrho_z(\bm r)\approx
\frac12\sum_i
\left[
|W_{\bm R_i}^{\uparrow}(\bm r)|^2
-|W_{\bm R_i}^{\downarrow}(\bm r)|^2
\right]
 +m_A\sum_i\eta_i
\left[
|W_{\bm R_i}^{\uparrow}(\bm r)|^2
+|W_{\bm R_i}^{\downarrow}(\bm r)|^2
\right]. 
\end{equation}
The first term arises from the spin-dependent Wannier envelopes inherited from the parent system, while the second reflects the additional checkerboard order. 
The checkerboard order preserves the spin-group symmetry $[C_2\Vert C_{4z}^{(\bm r_0)}]$, where
$C_{4z}^{(\bm r_0)}$ denotes a fourfold rotation about
the plaquette center $\bm r_0=(a/2,a/2)$.
The spatial rotation exchanges the two sublattices,
$\eta_{C_{4z}^{(\bm r_0)}i}=-\eta_i$.
Together with the Wannier-function relation in
Eq.~\eqref{SM_eq_C4zW}, we obtain
\begin{equation}
\varrho_z(C_{4z}^{(\bm r_0)}\bm r)
=-\varrho_z(\bm r). 
\end{equation}
Thus, the real-space spin polarization of the checkerboard state reverses sign under a fourfold rotation about the plaquette center.

\makeatletter
\let\@FMN@list\@empty
\makeatother

\end{document}